\documentclass[journal]{IEEEtran}
\usepackage{cite}
\usepackage{amsmath,amssymb,amsfonts}
 \usepackage{graphicx}
\usepackage{textcomp}
\usepackage{array}
\usepackage{multirow}
\usepackage{graphicx}
\newcolumntype{C}[1]{>{\centering\arraybackslash}m{#1}}

\usepackage{tikz,xcolor,hyperref}
\definecolor{lime}{HTML}{A6CE39}
\DeclareRobustCommand{\orcidicon}{%
	\begin{tikzpicture}
		\draw[lime, fill=lime] (0,0)
		circle [radius=0.16]
		node[white] {{\fontfamily{qag}\selectfont \tiny ID}};\draw[white, fill=white] (-0.0625,0.095)
		circle [radius=0.007];\end{tikzpicture}
	\hspace{-2mm}}
\foreach \x in {A, ..., Z}{%
	\expandafter\xdef\csname orcid\x\endcsname{\noexpand\href{https://orcid.org/\csname orcidauthor\x\endcsname}{\noexpand\orcidicon}}
}

\begin{document}

\title{GeoCLNO: Geometry-Conditioned Complex-Linear Neural Operator for Surface Current Prediction Toward RCS Analysis of 3-D PEC Targets}

\author{Ya-Ting Zhou\orcidC{}, Yongsheng Zhou\orcidA{},~\IEEEmembership{Member,~IEEE}, Bing Han\orcidF{},~\IEEEmembership{Member,~IEEE},\\ Ming Jin\orcidE{},~\IEEEmembership{Member,~IEEE}, Fei Ma\orcidD{},~\IEEEmembership{Member,~IEEE}, Fan Zhang\orcidB{}, \IEEEmembership{Senior  Member,~IEEE}

\thanks{ This work was supported in part by the National Natural Science Foundation of China under Grant No. 62331026 and No. 62671030, the Natural Science Foundation of Shandong Province under Grant ZR2024ZD19. \textit{(Corresponding author: Fan Zhang)}}
\thanks{Ya-Ting Zhou, Yongsheng Zhou, Ming Jin, Fei Ma and Fan Zhang are with the College of Information Science and Technology, Beijing University of Chemical Technology, Beijing 100029, China. (email: zhouyt@buct.edu.cn; zhyosh@mail.buct.edu.cn; jinming@mail.buct.edu.cn; mafei@mail.buct.edu.cn; zhangf@mail.buct.edu.cn)
}
\thanks{Bing Han is with the Aerospace Information Research Institute, Chinese Academy of Sciences, Beijing 100094, China, also with the National Key Laboratory of Target Cognition and Application Technology, Beijing 100190, China. (email: han\_bing@mail.ie.ac.cn)
}
\thanks{The experimental datasets and results are available at \url{https://doi.org/10.6084/m9.figshare.35188615.v1}.}%
}

\markboth{  }%
{Shell \MakeLowercase{\textit{et al.}}: A Sample Article Using IEEEtran.cls for IEEE Journals}

\maketitle

\begin{abstract}
Efficient surface current prediction for three-dimensional (3-D) perfect electric conductor (PEC) targets provides a physical basis for rapid electromagnetic scattering analysis in radar  applications. Existing prediction methods use joint nonlinear networks to map inputs to surface current density but overlook the conditional complex linearity between incident excitation and surface current implied by the electric field integral equation at fixed geometry and frequency, remaining sensitive to incident-condition coverage in training data. Moreover, surface current prediction must account for both nonlocal electromagnetic coupling and local current variations:  dense global interactions are costly, whereas local propagation alone cannot capture long-range coupling. To address these issues, we propose a Geometry-Conditioned Complex-Linear Neural Operator \mbox{(GeoCLNO)}. First, a geometry-conditioned response operator learning method based on the conditional complex-linear structure of the electric field integral equation is proposed. It separates the generation of geometry- and frequency-dependent response operator parameters from excitation-driven complex-linear propagation, reducing dependence on dense incident-condition sampling during training. Second, a geometry-conditioned complex-linear spatial operator sequentially applies global low-rank propagation and local neighborhood difference-based correction to capture nonlocal electromagnetic coupling and local current variations, respectively, while controlling spatial interaction costs and preserving complex linearity. In few-shot incident-angle experiments with 120 training samples, the proposed method achieves an average relative $L_2$ error of 3.898\% for surface current density across two sampling strategies, with an average error reduction of 73.5\% relative to Linear Attention Neural Operator (LinearNO).

\end{abstract}


\section{Introduction}
\label{sec:introduction}

\begin{figure}[!t]
\centering
\includegraphics[width=\columnwidth]{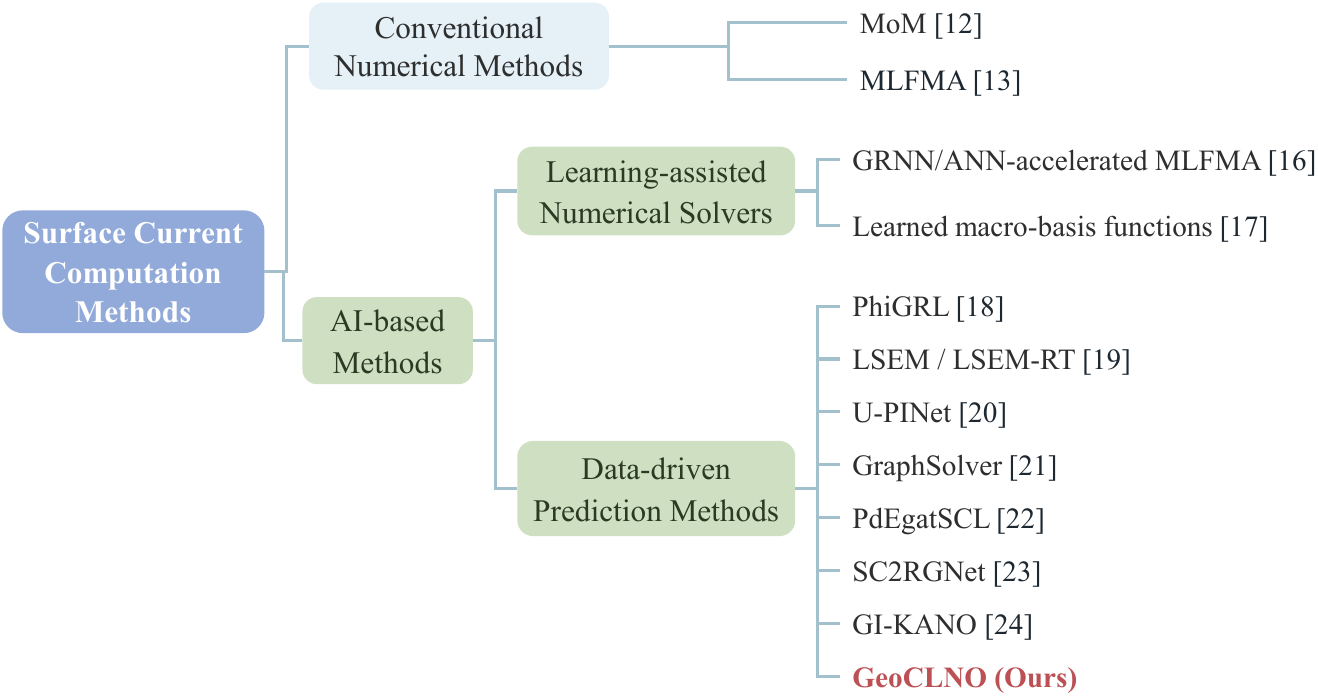}
\caption{Classification of surface current computation methods.}
\label{fig:rcsmethod}
\end{figure}

\IEEEPARstart{E}{lectromagnetic} scattering analysis of three-dimensional (3-D) perfect electric conductor (PEC) targets is important for radar applications such as target detection and recognition\cite{gaofei2026domainadaptation},\cite{gaofei2026o2former},\cite{zhangtao2025polsarship},\cite{langrongling2026vislam}, synthetic aperture radar (SAR) imaging and simulation\cite{zhou2025sar},\cite{li2025marine},\cite{liutao2026polarizationagile},\cite{zhangfan2026geodiffsar}, and simulated dataset generation for inverse synthetic aperture radar (ISAR)\cite{li2025ISARdate},\cite{zhu2026ISAR}. In SAR/ISAR applications, target scattering responses need to be evaluated under different target geometries, operating frequencies, incident directions, and polarization states to characterize their electromagnetic signatures across imaging conditions. For a PEC target, far-field integration of the surface current density induced by the incident field yields the scattered far field, from which the radar cross section (RCS) can be calculated for any observation direction\cite{knotteugene2004rcs}. Repeatedly solving for the induced current across these conditions can be computationally costly, making accurate and efficient surface current computation central to multi-condition electromagnetic scattering analysis.

Surface current computation methods can be broadly classified into conventional numerical methods and computational methods based on artificial intelligence (AI), as illustrated in Fig.~\ref{fig:rcsmethod}. Conventional numerical methods, such as the method of moments (MoM)~\cite{harringtonroger1993mom}, require more computation and memory as the target's electrical size and the number of discretized unknowns increase. The multilevel fast multipole algorithm (MLFMA)~\cite{songjm1995mlfma} accelerates matrix--vector products in iterative MoM solvers, but repeated solves across operating conditions remain costly. AI-based approaches have increasingly been applied to surface current computation and fall into two categories: learning-assisted numerical solvers and data-driven prediction methods\cite{liuche2023intelligentcomputing},\cite{YouJianWei2025intelligentem}. Learning-assisted numerical solvers\cite{sunjiajing2020mlfma},\cite{key2021macrobasis} employ learning models to accelerate specific computational steps in conventional numerical algorithms, while the overall solution process remains dependent on conventional numerical frameworks. In contrast, data-driven prediction methods directly learn mappings from target geometry and electromagnetic conditions to surface currents, enabling fast surface current prediction.

Research on data-driven surface current prediction for 3-D PEC targets has explored several directions, including integral-equation-guided learning, graph-based modeling, and neural-operator learning.  Among integral-equation-guided methods, PhiGRL~\cite{shan2024phigrl} iteratively updates Rao--Wilton--Glisson (RWG) current coefficients using combined field integral equation (CFIE) residuals. LSEM~\cite{wang2026lsem} represents the electromagnetic coupling operator in a latent space to emulate magnetic field integral equation (MFIE) iterations. Its extension, LSEM-RT, uses ray-tracing-guided connections to model long-range electromagnetic coupling. U-PINet~\cite{zhu2026upinet} combines local graph encoding with hierarchical long-range feature fusion and uses electric field integral equation (EFIE) residuals to constrain training. Graph-based methods exploit triangular-mesh topology to model electromagnetic interactions between surface facets. For example, GraphSolver\cite{shantao2026graphsolver} uses a graph neural network to solve the CFIE for 3-D conducting bodies. PdEgatSCL\cite{caohuilin2025pdegatscl} incorporates Green's-function values and spatial gradients as edge features for graph attention-based interaction modeling, and SC\(^2\)RGNet\cite{xue2026sc2rgnet} combines complex-valued encoding and decoding with real-valued graph propagation to capture amplitude–phase coupling. Neural-operator learning has also been explored, as exemplified by GI-KANO\cite{liaoyang2025gikano}, which combines Fourier neural operator (FNO), graph neural operator (GNO) and FastKAN for surface current prediction. Table~\ref{tab:method_comparison} compares these representative methods with the proposed approach in terms of inputs, local and global spatial interactions, and treatment of complex linearity.

Despite the progress made in these studies, representative surface current prediction methods still have limitations in two aspects: electromagnetic response modeling and spatial propagation mechanisms.

\textbf{(1)} Existing methods do not fully exploit the conditional complex-linear relationship between incident excitation and surface current under fixed target geometry and operating frequency. For data-driven prediction methods that directly learn input–output mappings, despite differences in network architectures, they generally follow a common modeling strategy: target geometry $\mathcal{G}$, operating frequency $f$, and incident excitation $\mathbf{g}$ are jointly provided as inputs to a joint nonlinear network to predict the surface current density $\widehat{\mathbf{J}}$:

    \begin{equation}
        \widehat{\mathbf{J}}
        =
        \mathcal{N}_{\mathbf{J}}
        \left(
        \mathcal{G}, f, \mathbf{g}
        \right),
        \label{eq:joint_mapping}
    \end{equation}
where $\mathcal{N}_{\mathbf{J}}$ represents the joint nonlinear prediction network. Although this formulation can approximate complex electromagnetic responses, it does not explicitly distinguish the geometry- and frequency-dependent response operator from the excitation-to-response mapping under fixed conditions, nor does it preserve the associated complex linearity. The model must therefore learn this physical property from training data, making its performance potentially dependent on incident-condition coverage, particularly when training samples are limited.

\begin{figure}[!t]
\centering
\includegraphics[width=\columnwidth]{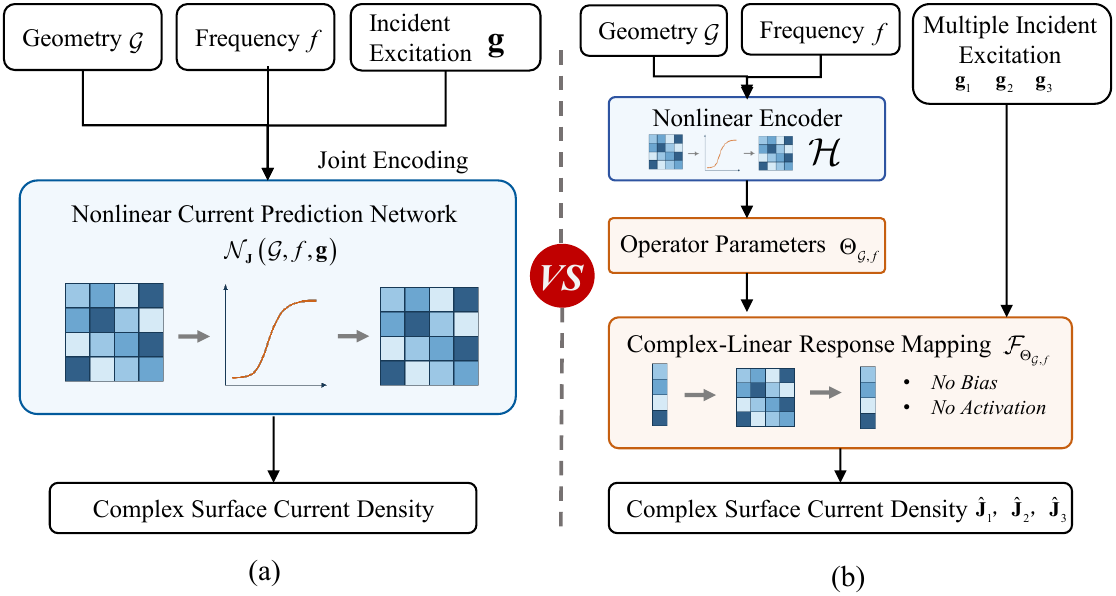}
\caption{Comparison of different input-output mapping strategies. (a) Joint nonlinear mapping. (b) Complex-linear mapping. }
\label{fig:mapping_comparison}
\end{figure}

In fact, the mathematical structure of the EFIE indicates that these two relationships are physically distinct\cite{jinjianming2015emfields}. For a 3-D PEC target, the EFIE integral operator is determined by the target geometry and operating frequency. When the EFIE admits a unique solution, the mapping from incident excitation to surface current is complex-linear for a fixed target geometry and operating frequency\cite{harringtonroger1993mom}. This provides a physical and mathematical basis for separating response operator modeling from the excitation-to-response process. Many studies on parameterized linear systems have incorporated governing-equation properties into neural-operator design. For example, VarMiON \cite{pateldhruv2024varmion} uses a variational formulation to guide network design, and Neural Green's Operators (NGOs) \cite{melchershugo2026ngo} learn parameterized Green's operators while preserving the linear dependence of solutions to partial differential equations on external excitation. However, this conditional complex-linear structure has not been explicitly exploited in existing surface current prediction methods for 3-D PEC targets.

\textbf{To address this issue,} guided by the EFIE, we reformulate the joint nonlinear fitting of target geometry, operating frequency, and incident excitation as a structured modeling process in which geometry and frequency determine the response operator, while incident excitation drives complex-linear propagation, as illustrated in Fig.~\ref{fig:mapping_comparison}. Specifically, a nonlinear geometry encoder $\mathcal{H}$ performs geometry-conditioned parameter generation, mapping the target geometry $\mathcal{G}$ and operating frequency $f$ to the response operator parameters $\Theta_{\mathcal{G},f}$. For fixed $\Theta_{\mathcal{G},f}$, the complex-linear response mapping $\mathcal{F}_{\Theta_{\mathcal{G},f}}$ transforms the incident excitation $\mathbf{g}$ into the predicted surface current density. The formulation is given by

    \begin{equation}
        \widehat{\mathbf{J}}
        =
        \mathcal{F}_{\Theta_{\mathcal{G},f}}(\mathbf{g}),
        \qquad
        \Theta_{\mathcal{G},f}
        =
        \mathcal{H}(\mathcal{G},f).
        \label{eq:response_mapping}
    \end{equation}

For a given target geometry and operating frequency, the response operator parameters are shared across different incident directions and polarization states. This formulation separates geometry-conditioned response operator learning from complex-linear propagation, explicitly incorporating the known physical structure into the network architecture.

\textbf{(2) }The spatial representation of the electromagnetic response operator needs to capture both nonlocal electromagnetic coupling and local current variations while maintaining manageable computational costs. In the EFIE, the Green's-function integral describes nonlocal electromagnetic interactions between different surface regions\cite{coifman1993fmmwave,zhaok2005aca}, whereas local geometric features, such as edges, corners, and abrupt changes in surface normals, may induce rapid local current variations\cite{michaeli1984edgecurrents}.

Existing surface-current prediction methods employ graph-based propagation, integral-equation residuals, latent-space coupling, and multiscale feature fusion to capture spatial interactions over different ranges. However, these mechanisms differ in how they organize global and local information and in their computational costs. Dense global interactions require evaluating interactions among a large number of surface elements, resulting in high computational and memory costs, whereas local neighborhood propagation alone cannot adequately capture nonlocal electromagnetic coupling. The spatial response operator must also preserve complex linearity at fixed geometry and frequency.

\textbf{To address this issue,} we develop a geometry-conditioned complex-linear structured spatial response operator, termed the Global–Local Operator $\mathcal{B}$, which sequentially combines global low-rank coupling with local neighborhood difference-based correction. Its propagation is expressed as

    \begin{equation}
        \mathcal{B}
        =
        \left(
        \mathbf{I}+\mathbf{L}^{\mathcal{G},f}
        \right)
        \left(
        \mathbf{I}+\mathbf{G}^{\mathcal{G},f}
        \right),
        \label{eq:global_local_operator}
    \end{equation}
where $\mathbf{I}$ is the identity operator on the complex hidden-state space, and $\mathbf{G}^{\mathcal{G},f}$ and $\mathbf{L}^{\mathcal{G},f}$ denote the global low-rank mapping and the local neighborhood correction mapping, respectively. First, the global low-rank mapping, conditioned on geometry and frequency, establishes nonlocal response relationships among different surface elements in a low-dimensional latent space at a reduced computational cost. Next, a geometry-conditioned local neighborhood difference-based correction refines the hidden state after global propagation by aggregating weighted differences between neighboring features, thereby capturing local spatial variations. The parameters of both mappings are determined solely by target geometry and operating frequency and are independent of the incident excitation and complex hidden state.

In summary, this article proposes a Geometry-Conditioned Complex-Linear Neural Operator (GeoCLNO) to predict surface currents on 3-D PEC targets for multi-condition electromagnetic scattering analysis. The main contributions are as follows:

\begin{itemize}
    \item A geometry-conditioned response operator learning method is proposed based on the conditional complex linearity of the EFIE. It separates geometry- and frequency-conditioned response operator parameter generation from excitation-driven complex-linear propagation, preserving complex linearity under fixed geometry and frequency while reducing repeated fitting of excitation--response relationships.

    \item A geometry-conditioned complex-linear spatial operator is proposed, combining global low-rank coupling with local neighborhood difference-based correction. Sequential global-to-local propagation captures nonlocal electromagnetic interactions and local current variations with manageable computational costs while preserving complex linearity.
\end{itemize}

By incorporating the physical response structure revealed by the EFIE into a neural operator, the proposed method shifts surface current prediction from joint nonlinear fitting toward physically structured response modeling, improving surface current prediction with limited incident samples.

The remainder of this article is structured as follows. \mbox{Section II} presents the theoretical formulation based on the EFIE. \mbox{Section III} details the proposed GeoCLNO. \mbox{Section IV} presents and discusses the experimental results. \mbox{Section V} concludes the article.



\begin{table}[!t]
\caption{Comparison of Representative Learning-Based Surface-Current Prediction Methods for 3-D PEC Targets}
\label{tab:method_comparison}
\centering
\scriptsize
\renewcommand{\arraystretch}{1.2}
\setlength{\tabcolsep}{1.5pt}

\resizebox{\columnwidth}{!}{%
\begin{tabular}{
>{\centering\arraybackslash}m{0.72in}
>{\centering\arraybackslash}m{1.38in}
>{\centering\arraybackslash}m{0.32in}
>{\centering\arraybackslash}m{0.46in}
>{\centering\arraybackslash}m{0.43in}
}
\hline

\textbf{Method} &
\textbf{Input} &
\textbf{Local} &
\shortstack[c]{\textbf{Global/}\\\textbf{nonlocal}} &
\shortstack[c]{\textbf{Complex-}\\\textbf{linear}} \\

\hline

PhiGRL
& Triangular surface mesh; frequency; incident direction
& $\checkmark$ & $\triangle$ & --- \\

LSEM/LSEM-RT
& Triangular surface mesh; frequency; incident magnetic field
& $\checkmark$ & $\triangle$ & --- \\

U-PINet
& Surface point cloud; frequency; incident electric field
& $\checkmark$ & $\checkmark$ & --- \\

GraphSolver
& Triangular surface mesh; incident direction
& $\checkmark$ & --- & --- \\

PdEgatSCL
& Triangular surface mesh; incident E/H fields
& $\checkmark$ & --- & --- \\

SC\(^2\)RGNet
& Triangular surface mesh; frequency; incident E/H fields
& $\checkmark$ & --- & --- \\

GI-KANO
& Surface point cloud; incident direction
& $\checkmark$ & $\checkmark$ & --- \\

\hline

\textbf{GeoCLNO (Ours)}
& Surface point cloud; frequency; tangential incident electric field
& $\checkmark$ & $\checkmark$ & $\checkmark$ \\

\hline
\end{tabular}%
}
\vspace{2pt}
\begin{minipage}{\columnwidth}
\scriptsize
\textit{Notes:}
$\checkmark$: Explicitly modeled;
$\triangle$: Partially or indirectly represented through
integral-equation residuals, ray-tracing-guided graph topology,
or related mechanisms;
---: No corresponding explicit modeling module or constraint
is included.
\end{minipage}

\end{table}

\section{Problem Formulation}
\label{sec:theory}

\subsection{EFIE-Based Surface Current Formulation}

\begin{figure*}[!t]
\centering
\includegraphics[width=\textwidth]{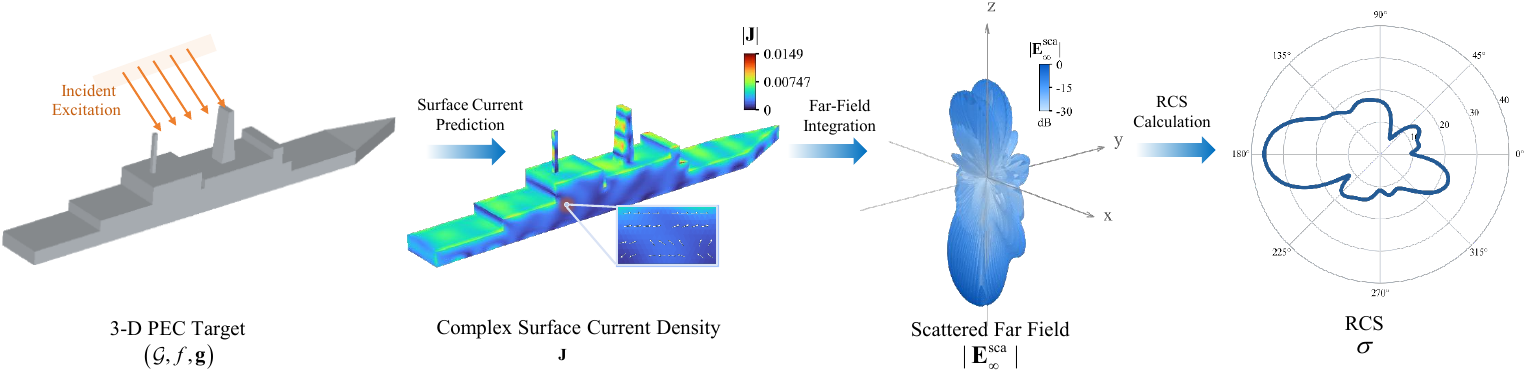}
\caption{Workflow for electromagnetic scattering analysis based on surface current prediction.}
\label{fig:rcs_workflow}
\end{figure*}

Consider a 3-D PEC target with surface $S$ and unit outward normal vector $\mathbf{n}(\mathbf{r})$ in homogeneous free space. Under the time-harmonic convention $e^{\mathrm{j}\omega t}$, an incident electric field $\mathbf{E}^{\mathrm{inc}}$ induces an equivalent surface current density $\mathbf{J}$ on the target. Let $k_0=2\pi/\lambda_0$ denote the free-space wavenumber, and
$G(\mathbf{r},\mathbf{r}')=e^{-\mathrm{j}k_0|\mathbf{r}-\mathbf{r}'|}/(4\pi|\mathbf{r}-\mathbf{r}'|)$
the free-space scalar Green's function. For a 3-D PEC target, the total tangential electric field vanishes on $S$, i.e., $\mathbf{n}(\mathbf{r})\times(\mathbf{E}^{\mathrm{inc}}(\mathbf{r})+\mathbf{E}^{\mathrm{sca}}(\mathbf{r}))=\mathbf{0}$. Applying this boundary condition yields the EFIE:
\begin{equation}
\begin{aligned}
\mathbf{n}(\mathbf{r})\times\mathbf{E}^{\mathrm{inc}}(\mathbf{r})
=&\mathrm{j}\omega\mu_0\mathbf{n}(\mathbf{r})\times
\Bigg[
\iint_S \mathbf{J}(\mathbf{r}')G(\mathbf{r},\mathbf{r}')\,\mathrm{d}S'\\
&+\frac{1}{k_0^2}\nabla
\iint_S
\big(\nabla'\cdot\mathbf{J}(\mathbf{r}')\big)
G(\mathbf{r},\mathbf{r}')\,\mathrm{d}S'
\Bigg],
\end{aligned}
\label{eq:efie}
\end{equation}
where $\mu_0$ is the permeability of free space, $\lambda_0$ is the free-space wavelength, and $\mathbf{r}'$ and $\mathbf{r}$ denote the source and observation points, respectively.

Define the right-hand-side operator in \eqref{eq:efie} as the EFIE integral operator (forward integral operator) $\mathcal{A}_{\mathcal{G},f}$, which is determined by the target surface geometry $\mathcal{G}$ and operating frequency $f$. With the incident excitation $\mathbf{g}(\mathbf{r})=\mathbf{n}(\mathbf{r})\times\mathbf{E}^{\mathrm{inc}}(\mathbf{r})$, the EFIE becomes

\begin{equation}
\mathcal{A}_{\mathcal{G},f}(\mathbf{J})=\mathbf{g}.
\label{eq:efie_operator}
\end{equation}

For a 3-D PEC target in free space, fixing $\mathcal{G}$ and $f$ means that changes in incident direction and polarization affect only $\mathbf{g}$, leaving $\mathcal{A}_{\mathcal{G},f}$ unchanged. Since integration, differentiation, and cross-product operations in the EFIE are complex-linear, the operator satisfies the following relation for arbitrary surface current densities $\mathbf{J}_1$, $\mathbf{J}_2$ and complex scalars $\xi_1,\xi_2\in\mathbb{C}$:

\begin{equation}
\begin{aligned}
\mathcal{A}_{\mathcal{G},f}
\left(\xi_1\mathbf{J}_1+\xi_2\mathbf{J}_2\right)
=\xi_1\mathcal{A}_{\mathcal{G},f}(\mathbf{J}_1)+\xi_2\mathcal{A}_{\mathcal{G},f}(\mathbf{J}_2).
\end{aligned}
\label{eq:operator_linearity}
\end{equation}

When the EFIE is uniquely solvable for the excitations under consideration, its inverse $\mathcal{M}_{\mathcal{G},f}=\mathcal{A}_{\mathcal{G},f}^{-1}$ defines the electromagnetic response operator:
\begin{equation}
\mathbf{J}=\mathcal{M}_{\mathcal{G},f}(\mathbf{g}).
\label{eq:response_operator}
\end{equation}

The inverse is also complex-linear. Thus, for fixed $\mathcal{G}$ and $f$, the same response operator maps different incident excitations to their corresponding surface current densities.

Motivated by this property, GeoCLNO introduces the geometry- and frequency-conditioned mapping $\mathcal{F}_{\Theta_{\mathcal{G},f}}$ in \eqref{eq:response_mapping} to learn the EFIE response operator while explicitly preserving its complex-linear dependence on incident excitation. The network takes the tangential incident electric field $\mathbf{E}_t^{\mathrm{inc}}$ as input, and the relation $\mathbf{g}=\mathbf{n}\times\mathbf{E}_t^{\mathrm{inc}}$ defines a complex-linear bijection on the tangent plane. Thus, for fixed $\Theta_{\mathcal{G},f}$, the mapping satisfies the following relation for incident excitations $\mathbf{g}_1$ and $\mathbf{g}_2$:
\begin{equation}
\begin{aligned}
\mathcal{F}_{\Theta_{\mathcal{G},f}}
\left(\xi_1\mathbf{g}_1+\xi_2\mathbf{g}_2\right)
=\xi_1\mathcal{F}_{\Theta_{\mathcal{G},f}}
\left(\mathbf{g}_1\right)+\xi_2\mathcal{F}_{\Theta_{\mathcal{G},f}}
\left(\mathbf{g}_2\right).
\end{aligned}
\label{eq:complex_linearity}
\end{equation}

Since $\Theta_{\mathcal{G},f}$ depends only on the target geometry and operating frequency, it is shared across incident directions and polarization states for a fixed target geometry and frequency. To predict the surface current density under a new incident condition at fixed geometry and frequency, the tangential incident electric field is updated and passed through the same response mapping.

\subsection{Far-Field Scattering Analysis from Predicted Currents}
\label{subsec:rcs_calculation}

Given the predicted complex surface current density $\widehat{\mathbf{J}}$, the scattered electric field in a specified observation direction is computed by far-field integration. Under the far-field approximation, it is expressed as~\cite{knotteugene2004rcs}
\begin{equation}
\mathbf{E}^{\mathrm{sca}}
=
\frac{\mathrm{j}k_{0}\eta_{0}e^{-\mathrm{j}k_{0}r}}{4\pi r}
\widehat{\mathbf{r}}\times
\left[
\widehat{\mathbf{r}}\times
\iint_{S}
\widehat{\mathbf{J}}(\mathbf{r}')
e^{\mathrm{j}k_{0}\widehat{\mathbf{r}}\cdot\mathbf{r}'}
\,\mathrm{d}S'
\right],
\label{eq:scattered_electric_field}
\end{equation}
where $\eta_0$ is the free-space wave impedance, $r$ is the distance from the coordinate origin to the observation point, and $\widehat{\mathbf{r}}$ is the unit vector pointing from the origin toward that point.

The RCS characterizes target scattering under specified incident and observation conditions and is defined as
\begin{equation}
\sigma
=
\lim_{r\rightarrow\infty}
4\pi r^{2}
\frac{
\left|\mathbf{E}^{\mathrm{sca}}\right|^{2}
}{
\left|\mathbf{E}^{\mathrm{inc}}\right|^{2}
}.
\label{eq:rcs_definition}
\end{equation}

For quantitative evaluation, the RCS is converted from its linear value to dBsm using $\sigma_{\mathrm{dBsm}}=10\log_{10}(\sigma)$. For a fixed incident condition, the same predicted current density can be used to evaluate the scattered far field and RCS in multiple observation directions. Fig.~\ref{fig:rcs_workflow} illustrates the electromagnetic scattering analysis workflow from surface current prediction to far-field reconstruction and RCS evaluation.

\section{Geometry-Conditioned Complex-Linear Neural Operator (GeoCLNO)}
\label{sec:geoclno}

\subsection{Overall Architecture}
\label{subsec:overall_architecture}

\begin{figure*}[!t]
\centering
\includegraphics[width=\textwidth]{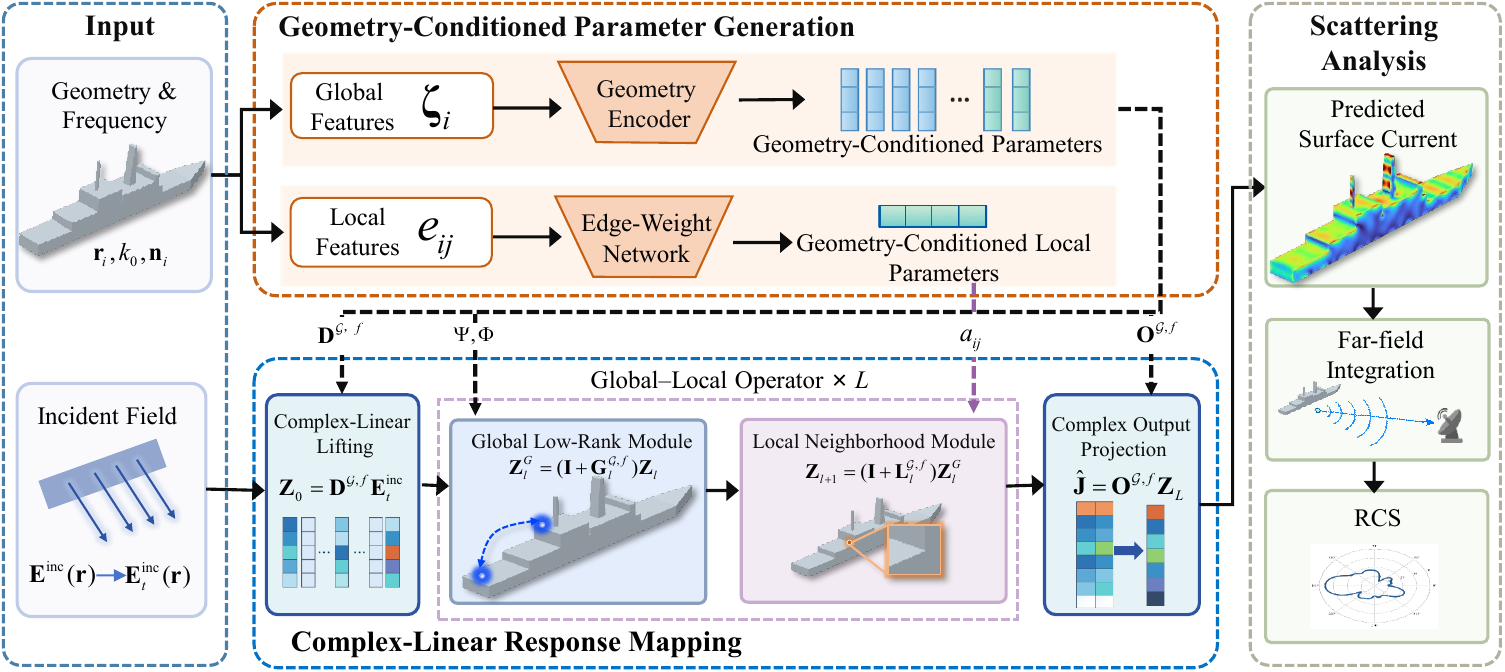}
\caption{Overall architecture of the proposed GeoCLNO.}
\label{fig:geoclno_architecture}
\end{figure*}

The overall architecture of GeoCLNO is illustrated in Fig.~\ref{fig:geoclno_architecture}. The network takes the target surface geometry $\mathcal{G}$, operating frequency $f$, and complex incident electric field $\mathbf{E}^{\mathrm{inc}}$ as inputs and predicts the three-component complex surface current density. It consists of two main components: geometry-conditioned parameter generation and complex-linear response mapping.

In the geometry-conditioned parameter generation component, global and local geometric features are extracted from the target geometry and operating frequency. Specifically, the global features $\boldsymbol{\zeta}_i$ are processed by the Geometry Encoder to generate geometry-conditioned parameters for the complex-linear lifting, global low-rank module, and complex output projection. In parallel, the local features $\mathbf{e}_{ij}$, constructed from spatial adjacency relationships, are processed by the edge-weight network to generate geometry-conditioned local parameters for the local neighborhood module.

In the complex-linear response mapping component, the tangential incident electric field $\mathbf{E}_{t}^{\mathrm{inc}}$ is first mapped to an initial complex hidden field $\mathbf{Z}_{0}$ through the complex-linear lifting using the generated geometry-conditioned parameters. The hidden field is then propagated through $L$ successive Global--Local Operators, each consisting of a global low-rank module followed by a local neighborhood module. Finally, the complex output projection maps the propagated hidden field to the predicted complex surface current density $\widehat{\mathbf{J}}$. The predicted surface current density is then used for electromagnetic scattering analysis.

\subsection{Geometry-Conditioned Parameter Generation}
\label{subsec:geometry_conditioned_parameter_generation}

For a 3-D PEC target discretized into $N$ triangular elements, the global geometric features are constructed from the centroid coordinates $\mathbf{r}_i=(x_i,y_i,z_i)\in\mathbb{R}^3$, the unit outward normal vectors $\mathbf{n}_i=(n_{xi},n_{yi},n_{zi})\in\mathbb{R}^3$ of the elements, and the free-space wavenumber $k_0$. Accordingly, the geometry-conditioned feature vector of the $i$-th element is defined as
\begin{equation}
    \boldsymbol{\zeta}_i
    =
    \left[
    k_0\mathbf{r}_i,\mathbf{n}_i
    \right],
    \label{eq:geometry_conditioned_feature}
\end{equation}
where the wavenumber-scaled coordinates $k_0\mathbf{r}_i$ express the element positions in electrical dimensions, allowing the geometry-conditioned features to encode both geometric and frequency information.

The geometry-conditioned features of all surface elements are mapped into an $H$-dimensional feature space through a geometry encoder, yielding the geometric feature matrix:

\begin{equation}
    \mathbf{H}^{G}
    =
    \left[
    \mathbf{h}_1^{G},
    \mathbf{h}_2^{G},
    \ldots,
    \mathbf{h}_N^{G}
    \right]^T
    \in\mathbb{R}^{N\times H},
    \label{eq:global_geometric_features}
\end{equation}
where $\mathbf{h}_i^{G}\in\mathbb{R}^{H}$ denotes the geometric feature vector of the $i$-th element. The resulting matrix $\mathbf{H}^{G}$ provides the global geometric features for subsequent generation of response operator parameters.

To characterize local geometric relationships, the $K$-Nearest Neighbors (KNN) of each element $i$ are identified based on centroid coordinates, forming the local neighborhood $\mathcal{N}_K(i)$. For each neighboring element $j\in\mathcal{N}_K(i)$, the local edge feature vector is defined as
\begin{equation}
\begin{aligned}
    \mathbf{e}_{ij}
    =
    \Bigg[
    \hat{\mathbf{r}}_{ij},
    \frac{d_{ij}}{\bar{d}_i},
    k_0d_{ij},
    \mathbf{n}_i^T\mathbf{n}_j,\mathbf{n}_i^T\hat{\mathbf{r}}_{ij},
    \mathbf{n}_j^T\hat{\mathbf{r}}_{ij}
    \Bigg],
\end{aligned}
\label{eq:local_edge_features}
\end{equation}
where $\hat{\mathbf{r}}_{ij}$ and $d_{ij}$ denote the relative direction and inter-element distance, respectively, and $\bar{d}_i$ denotes the arithmetic mean of the distances from the centroid of element $i$ to the centroids of its $K$ neighboring elements.  The term $k_0d_{ij}$ characterizes the local geometric scale relative to the operating wavelength, while the normal-related terms describe changes in local surface orientation.

Based on the above geometric features, GeoCLNO generates the geometry-conditioned parameters $\Theta_{\mathcal{G},f}$ required for the complex-linear response mapping through learnable mappings, as defined in \eqref{eq:response_mapping}. The parameter set includes the complex lifting matrix $\mathbf{D}^{\mathcal{G},f}$, the global feature mappings $\Phi(\mathbf{Q}_l^{i})$ and $\Psi(\mathbf{K}_l^{i})$, the local neighborhood weights $a_{ij}$, and the complex output projection matrix $\mathbf{O}^{\mathcal{G},f}$. All these parameters are determined by the target geometry and operating frequency and remain fixed during the subsequent complex-linear response mapping for a given target and operating frequency.

\subsection{Complex-Linear Response Mapping}
\label{subsec:complex_linear_response_mapping}
The complex-linear response mapping transforms the tangential incident electric field into the predicted surface current density through complex-linear lifting, sequential Global--Local propagation, and complex output projection, using parameters conditioned on the target geometry and operating frequency.

\subsubsection{Complex-Linear Lifting}
\label{subsubsec:complex_linear_lifting}
For a uniform plane wave with a unit propagation direction vector $\widehat{\mathbf{k}}$ and a unit polarization vector $\mathbf{p}$, where $\mathbf{p}\cdot\widehat{\mathbf{k}}=0$, the complex incident electric field is expressed as

\begin{equation}
\mathbf{E}^{\mathrm{inc}}(\mathbf{r})
=
E_0\mathbf{p}
\exp\left(-\mathrm{j}k_0\widehat{\mathbf{k}}\cdot\mathbf{r}\right),
\label{eq:incident_field}
\end{equation}
where $E_0$ denotes the incident-field amplitude. Since only the tangential component of the incident electric field excites the surface current on a 3-D PEC, the incident field is projected onto the surface tangent plane to obtain the complex tangential incident electric field:

\begin{equation}
\mathbf{E}_{t}^{\mathrm{inc}}(\mathbf{r})
=
\left(\mathbf{I}-\mathbf{n}\mathbf{n}^{T}\right)
\mathbf{E}^{\mathrm{inc}}(\mathbf{r}).
\label{eq:tangential_incident_field}
\end{equation}

GeoCLNO uses $\mathbf{E}_{t}^{\mathrm{inc}}$ as its network input. At fixed target geometry and operating frequency, changing the incident direction or polarization updates only the tangential incident field.

To preserve the complex-linear structure of the response mapping, GeoCLNO employs complex-linear lifting to map the complex tangential incident electric field into a high-dimensional complex-valued feature space without bias terms or nonlinear activations. A shared complex lifting matrix across all surface elements cannot adequately capture the effects of spatial location and local geometric conditions. Therefore, a geometry-conditioned complex lifting matrix $\mathbf{D}_{i}^{\mathcal{G},f}\in\mathbb{C}^{H\times 3}$ is generated from the geometric feature $\mathbf{h}_{i}^{G}$ of the $i$th element, yielding the initial complex hidden feature:
\begin{equation}
\mathbf{Z}_{0,i}
=
\mathbf{D}_{i}^{\mathcal{G},f}
\mathbf{E}_{t,i}^{\mathrm{inc}}.
\label{eq:complex_linear_lifting}
\end{equation}

The hidden features of all surface elements are assembled into the initial complex hidden field $\mathbf{Z}_{0}=[\mathbf{Z}_{0,1},\ldots,\mathbf{Z}_{0,N}]^{T}\in\mathbb{C}^{N\times H}$. For fixed target geometry and operating frequency, the lifting matrices $\mathbf{D}^{\mathcal{G},f}=\{\mathbf{D}_{i}^{\mathcal{G},f}\}_{i=1}^{N}$ remain unchanged, ensuring that the mapping from $\mathbf{E}_{t}^{\mathrm{inc}}$ to $\mathbf{Z}_{0}$ is complex-linear. Thus, geometric conditions determine the lifting parameters, while the incident excitation undergoes only complex-linear mapping, providing the initial features for subsequent complex-linear propagation through the Global--Local Operator.

\subsubsection{Global--Local Operator}
\label{subsubsec:global_local_operator}

The Global--Local Operator first propagates information across the target surface through a low-rank latent representation and then refines the resulting features through local neighborhood differences. The global stage follows latent-space interaction mechanisms used in neural operators~\cite{haozhongkai2023gnot},\cite{zhouhang2026transolver3},\cite{huwenjie2026linearno}. The local stage operates on the globally propagated features to resolve variations between neighboring elements.

\begin{figure}[!t]
\centering
\includegraphics[width=0.80\columnwidth]{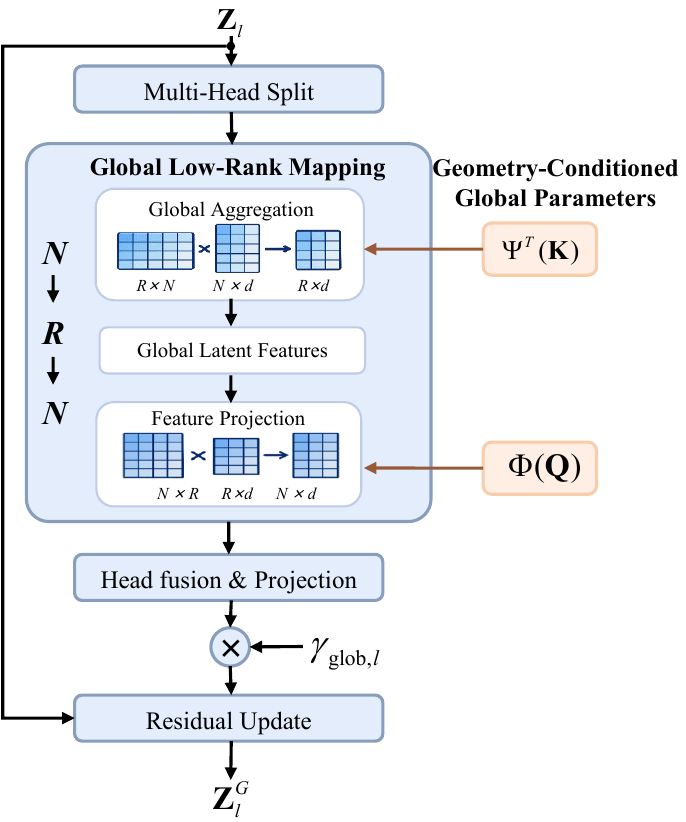}
\caption{Architecture of the global low-rank module.}
\label{fig:global_module}
\end{figure}

Let the complex hidden state at the input of the $l$-th operator block be $\mathbf{Z}_{l}\in\mathbb{C}^{N\times H}$. The global low-rank module introduces $R$ latent variables, where $R\ll N$, to mediate information exchange among surface elements without explicitly computing all pairwise interactions. Its architecture is illustrated in Fig.~\ref{fig:global_module}.

The hidden channels are divided into $h$ heads, each with dimension $d=H/h$. For the $i$-th head, the geometry branch generates two global feature mappings from the geometry feature matrix $\mathbf{H}^{G}$:

\begin{equation}
\begin{aligned}
\Phi(\mathbf{Q}_{l}^{i})
&=\operatorname{Softmax}_{R}
\left(\mathbf{H}^{G}\mathbf{W}_{Q,l}^{i}\right),\\
\Psi(\mathbf{K}_{l}^{i})
&=\operatorname{Softmax}_{N}
\left(\mathbf{H}^{G}\mathbf{W}_{K,l}^{i}\right),
\end{aligned}
\label{eq:global_feature_mapping}
\end{equation}
where $\mathbf{W}_{Q,l}^{i}$ and $\mathbf{W}_{K,l}^{i}$ are learnable parameters. The two mappings are normalized along the latent variable and surface element dimensions, respectively. Since the resulting mappings depend on geometry and frequency through $\mathbf{H}^{G}$, they are independent of the complex hidden state and can be reused across incident conditions.

The complex hidden features of the $i$-th head are aggregated into the latent space:

\begin{equation}
\mathbf{S}_{l}^{i}
=\Psi^{T}(\mathbf{K}_{l}^{i})\mathbf{Z}_{l}^{i}
\in\mathbb{C}^{R\times d},
\label{eq:global_latent_aggregation}
\end{equation}
where $\mathbf{S}_{l}^{i}$ denotes the global latent features, with each latent variable aggregating information from multiple surface elements to encode global context.

The latent features are then mapped back to the surface element space using $\Phi(\mathbf{Q}_{l}^{i})$:

\begin{equation}
\mathbf{\tilde{Z}}_{l}^{i}
=\Phi(\mathbf{Q}_{l}^{i})\mathbf{S}_{l}^{i}
\in\mathbb{C}^{N\times d}.
\label{eq:global_feature_reconstruction}
\end{equation}

The corresponding global feature mapping satisfies

\begin{equation}
\operatorname{rank}\left[
\Phi(\mathbf{Q}_{l}^{i})
\Psi^{T}(\mathbf{K}_{l}^{i})
\right]\leq R.
\label{eq:global_rank_constraint}
\end{equation}

After multi-head global mapping and channel fusion, the hidden state is updated using a bias-free complex-linear projection $\mathbf{W}_{l}\in\mathbb{C}^{H\times H}$ and a learnable residual scaling parameter $\gamma_{\operatorname{glob},l}$:

\begin{equation}
\mathbf{Z}_{l}^{G}
=\mathbf{Z}_{l}
+\gamma_{\operatorname{glob},l}
\mathbf{\tilde{Z}}_{l}\mathbf{W}_{l}
\in\mathbb{C}^{N\times H},
\label{eq:global_residual_update}
\end{equation}
where $\widetilde{\mathbf{Z}}_l$ denotes the fused output of all heads.

For compactness, the multi-head low-rank mapping, channel fusion, and residual update are collectively expressed as

\begin{equation}
\mathbf{Z}_{l}^{G}
=\left(\mathbf{I}+\mathbf{G}_{l}^{\mathcal{G},f}\right)
\mathbf{Z}_{l},
\label{eq:global_operator}
\end{equation}
where $\mathbf{G}_{l}^{\mathcal{G},f}$ denotes the global residual operator determined by geometry and frequency. Accordingly, the global update is complex-linear with respect to $\mathbf{Z}_{l}$. The resulting $\mathbf{Z}_{l}^{G}$ encodes global contextual information and serves as the input to the subsequent local neighborhood module. The two latent-space products reduce the cost of the global spatial mixing from $\mathcal{O}(N^2H)$ for dense pairwise interactions to $\mathcal{O}(NRH)$. In this factorized implementation, the $N\times N$ interaction matrix is never formed explicitly.

\begin{figure}[!t]
\centering
\includegraphics[width=0.80\columnwidth]{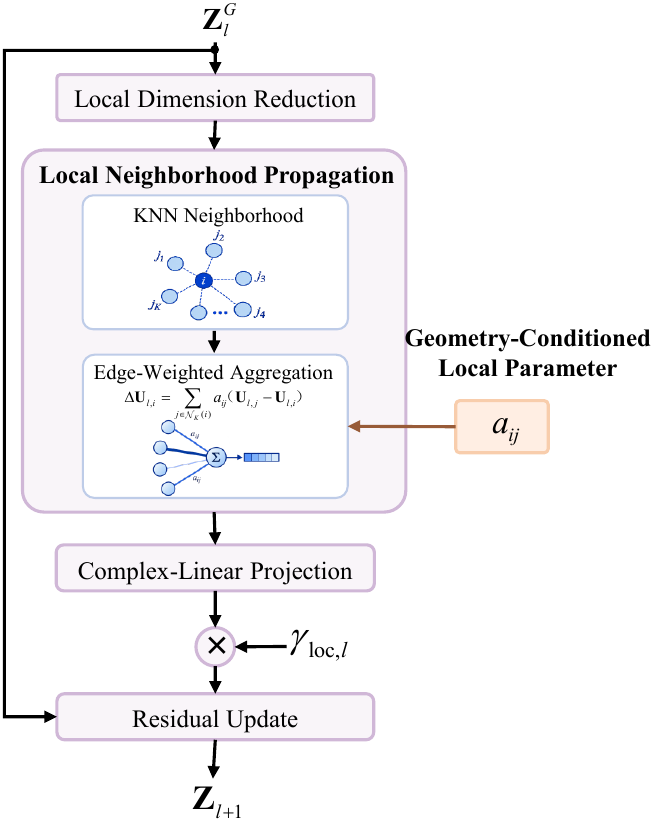}
\caption{Architecture of the local neighborhood module.}
\label{fig:local_module}
\end{figure}

Although the global low-rank module captures long-range interactions, it remains insufficient for resolving rapid local current variations near edges, corners, and regions with abrupt changes in surface normals. We therefore introduce the local neighborhood module after global propagation to refine the globally contextualized hidden state. Its architecture is illustrated in Fig.~\ref{fig:local_module}.

Using the local edge features $\mathbf{e}_{ij}$ defined in \eqref{eq:local_edge_features}, a learnable edge-weight mapping network $f_{\text{edge}}(\cdot)$ computes interaction scores between neighboring surface elements. These scores are normalized within each KNN neighborhood to obtain the local neighborhood weights:

\begin{equation}
a_{ij}
=
\frac{
\exp\left(f_{\text{edge}}(\mathbf{e}_{ij})\right)
}{
\displaystyle\sum_{m\in\mathcal{N}_{K}(i)}
\exp\left(f_{\text{edge}}(\mathbf{e}_{im})\right)
}.
\label{eq:local_neighborhood_weights}
\end{equation}

To reduce the cost of channel-wise neighborhood propagation, a bias-free complex-linear projection maps the globally updated hidden state into a low-dimensional local feature space:

\begin{equation}
\mathbf{U}_{l}
=\mathbf{Z}_{l}^{G}\mathbf{P}_{l}^{\downarrow},
\label{eq:local_feature_projection}
\end{equation}
where $\mathbf{P}_{l}^{\downarrow}\in \mathbb{C}^{H\times H_{\mathrm{loc}}}$ denotes the bias-free complex-linear down-projection matrix, which reduces the feature dimension from $H$ to $H_{\mathrm{loc}}$.

The local difference is then calculated in this low-dimensional feature space using the neighborhood weights:

\begin{equation}
\Delta\mathbf{U}_{l,i}
=
\sum_{j\in\mathcal{N}_{K}(i)}
a_{ij}(\mathbf{U}_{l,j}
-\mathbf{U}_{l,i}).
\label{eq:local_difference}
\end{equation}

This difference measures the deviation of the neighborhood-weighted features from the central element. It vanishes when all features within a neighborhood are identical, allowing the local operator to focus on spatial variations between neighboring elements and complement global propagation through local neighborhood difference-based correction.

A bias-free complex-linear up-projection matrix $\mathbf{P}_{l}^{\uparrow}\in \mathbb{C}^{H_{\mathrm{loc}}\times H}$ then maps the local correction back to the original $H$-dimensional hidden space, followed by a residual update:

\begin{equation}
\mathbf{Z}_{l+1}
=\mathbf{Z}_{l}^{G}
+\gamma_{\text{loc},l}
\Delta\mathbf{U}_{l}\mathbf{P}_{l}^{\uparrow},
\label{eq:local_residual_update}
\end{equation}
where $\Delta\mathbf{U}_l$ stacks the local differences $\Delta\mathbf{U}_{l,i}$ over all surface elements, and $\gamma_{\mathrm{loc},l}$ is the local residual scaling factor.

Equivalently, the local update is expressed as

\begin{equation}
\mathbf{Z}_{l+1}
=\left(\mathbf{I}+\mathbf{L}_{l}^{\mathcal{G},f}\right)
\mathbf{Z}_{l}^{G},
\label{eq:local_operator}
\end{equation}
where $\mathbf{L}_{l}^{\mathcal{G},f}$ denotes the local residual operator conditioned on geometry and frequency. Since the KNN neighborhoods are determined by target geometry, while the local interaction weights are conditioned on geometry- and frequency-dependent edge features, the dimensionality reduction, neighborhood aggregation, and dimensionality expansion are linear with respect to the complex hidden state. Thus, the local neighborhood module preserves complex linearity under fixed geometry and frequency conditions.

Following the Global–Local Operator defined in \eqref{eq:global_local_operator}, we denote its block-specific form at the \(l\)-th operator block by \(\mathcal{B}_{l}\). The hidden state is propagated as
\begin{equation}
\mathbf{Z}_{l+1}
=\mathcal{B}_{l}\mathbf{Z}_{l}.
\label{eq:operator_block_propagation}
\end{equation}

After \(L\) operator blocks, the final complex hidden state is obtained as
\begin{equation}
\mathbf{Z}_{L}
=\mathcal{B}_{L-1}\mathcal{B}_{L-2}\cdots
\mathcal{B}_{0}\mathbf{Z}_{0}.
\label{eq:final_hidden_state}
\end{equation}

The global update precedes the local correction, so the local module operates on features that already contain global context. The propagation order affects the block mapping whenever $\mathbf{G}_{l}^{\mathcal{G},f}\mathbf{L}_{l}^{\mathcal{G},f}\neq\mathbf{L}_{l}^{\mathcal{G},f}\mathbf{G}_{l}^{\mathcal{G},f}$. At fixed geometry and frequency, the composition of the two complex-linear updates remains complex-linear. The final hidden state $\mathbf{Z}_{L}$ is then fed into the complex output projection to reconstruct the surface current.

\subsubsection{Complex Output Projection}
\label{subsubsec:complex_output_projection}

To reconstruct the complex surface current over the 3-D target surface, a geometry-conditioned complex output projection is employed to map the hidden features back to the three-component complex surface current.

For the $i$-th surface element, the complex output projection matrix $\mathbf{O}_{i}^{\mathcal{G},f}\in\mathbb{C}^{3\times H}$ is generated from its geometry feature $\mathbf{h}_{i}^{\mathcal{G}}$, yielding the predicted surface current density:

\begin{equation}
\widehat{\mathbf{J}}_{i}
=\mathbf{O}_{i}^{\mathcal{G},f}\mathbf{Z}_{L,i}.
\label{eq:complex_output_projection}
\end{equation}

The predictions are assembled into the complex surface current over the target surface:

\begin{equation}
\widehat{\mathbf{J}}
=\left[\widehat{\mathbf{J}}_{1},\ldots,
\widehat{\mathbf{J}}_{N}\right]^{T}
\in\mathbb{C}^{N\times 3}.
\end{equation}

Since $\mathbf{O}_{i}^{\mathcal{G},f}$ depends only on geometry and frequency, it is independent of the incident excitation. Thus, the projection preserves complex linearity with respect to $\mathbf{Z}_{L,i}$.

Combining the complex-linear lifting, Global--Local Operator, and complex output projection, the overall network mapping from the complex tangential incident electric field to the surface current is expressed as

\begin{equation}
\widehat{\mathbf{J}}
=
\widetilde{\mathcal{F}}_{\Theta_{\mathcal{G},f}}
\left(\mathbf{E}_{t}^{\mathrm{inc}}\right),
\label{eq:overall_complex_linear_mapping}
\end{equation}
where $\widetilde{\mathcal{F}}_{\Theta_{\mathcal{G},f}}$ denotes the network mapping corresponding to the EFIE response mapping in \eqref{eq:response_mapping} under the tangential-field input representation established above. The overall mapping can be further expressed as

\begin{equation}
    \widetilde{\mathcal{F}}_{\Theta_{\mathcal{G},f}}
    =
    \mathbf{O}^{\mathcal{G},f}
    \mathcal{B}_{L-1}
    \cdots
    \mathcal{B}_{0}
    \mathbf{D}^{\mathcal{G},f}.
    \label{eq:expanded_complex_linear_mapping}
\end{equation}

The additivity established in \eqref{eq:complex_linearity} is preserved under this equivalent input representation. Accordingly, the network satisfies the zero-input property

\begin{equation}
\widetilde{\mathcal{F}}_{\Theta_{\mathcal{G},f}}(\mathbf{0})=\mathbf{0},
\label{eq:zero_input_property}
\end{equation}
amplitude homogeneity

\begin{equation}
\widetilde{\mathcal{F}}_{\Theta_{\mathcal{G},f}}
\left(c\mathbf{E}_{t}^{\mathrm{inc}}\right)
=
c\widetilde{\mathcal{F}}_{\Theta_{\mathcal{G},f}}
\left(\mathbf{E}_{t}^{\mathrm{inc}}\right),
\quad c\in\mathbb{R}_{+},
\label{eq:amplitude_scaling}
\end{equation}
and global phase equivariance

\begin{equation}
\widetilde{\mathcal{F}}_{\Theta_{\mathcal{G},f}}
\left(e^{j\beta}\mathbf{E}_{t}^{\mathrm{inc}}\right)
=
e^{j\beta}
\widetilde{\mathcal{F}}_{\Theta_{\mathcal{G},f}}
\left(\mathbf{E}_{t}^{\mathrm{inc}}\right).
\label{eq:global_phase_equivariance}
\end{equation}

By enforcing this complex-linear structure, the network avoids repeatedly learning the excitation--response superposition relationship prescribed by the electromagnetic equations from limited training samples. Instead, its capacity can focus on representing spatial response characteristics associated with the target geometry and operating frequency. Consequently, unseen incident directions and polarization states can be processed using the same response operator parameters under fixed geometry and frequency, improving prediction consistency and generalization capability across incident conditions.

\subsection{Loss Function}
\label{subsec:loss_function}

The model is trained using a relative $L_2$ loss between the predicted and MoM reference surface current densities. The loss normalizes the error of each sample by the norm of its reference current density before averaging over the batch, reducing the influence of current magnitude variations across samples.

For a batch of $M$ samples, let $\widehat{\mathbf{J}}^{m}$ and $\mathbf{J}^{m}$ denote the predicted and reference surface current densities of the $m$-th sample, respectively. The relative $L_{2}$ loss is defined as
\begin{equation}
\mathcal{L}_{J}
=
\frac{1}{M}
\sum_{m=1}^{M}
\frac{
\left\|
\widehat{\mathbf{J}}^{m}
-\mathbf{J}^{m}
\right\|_{2}
}{
\left\|\mathbf{J}^{m}\right\|_{2}
+\varepsilon
},
\label{eq:relative_l2_loss}
\end{equation}
where $\varepsilon$ is a small positive constant used to prevent division by zero, and $\|\cdot\|_2$ denotes the Euclidean norm after vectorization, which is equivalent to the Frobenius norm of the matrix. The model parameters are optimized by minimizing $\mathcal{L}_J$ to fit the reference solutions across targets and incident conditions.

\section{Experimental Results and Analysis}
This section presents the experimental settings and results to evaluate the prediction accuracy, effectiveness, and generalization capability of the proposed GeoCLNO.

\subsection{Datasets}

\begin{figure}[!t]
\centering
\includegraphics[width=\columnwidth]{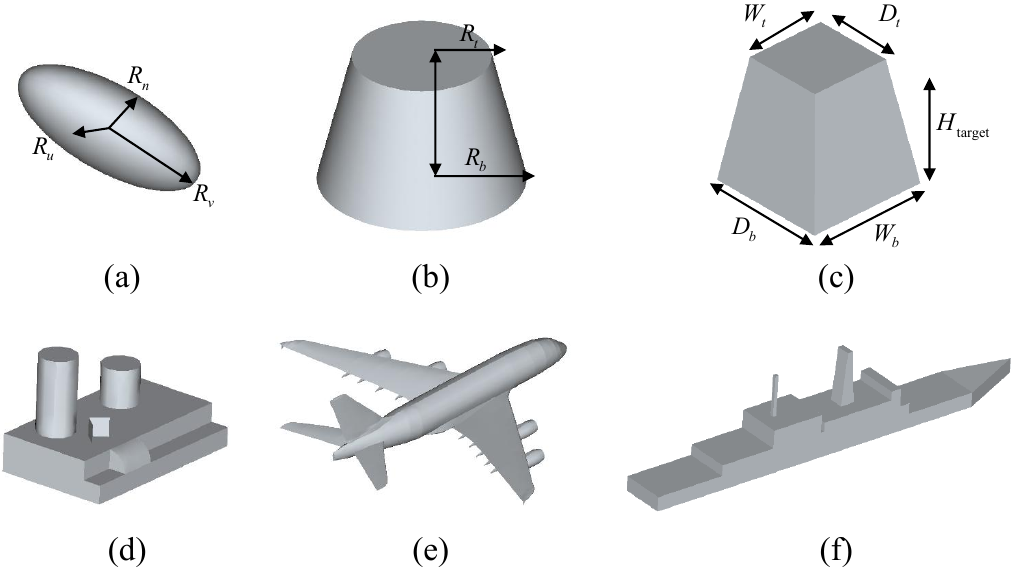}
\caption{Geometries of six types of 3-D PEC targets. (a) Spheroid. (b) Conical frustum. (c) Hexahedron. (d) SLICY target. (e) Airplane. (f) Ship.}
\label{fig:exp1}
\end{figure}

Six types of 3-D PEC targets were selected to construct the electromagnetic scattering datasets: four basic targets (Spheroid, Conical frustum, Hexahedron, and SLICY target\cite{liujin2020scatteringcenter,Xing2026CAC-RMA}) and two complex targets (Ship and Airplane). These targets cover diverse geometric characteristics, including smooth curved surfaces, planar facets, sharp edges, and intricate local structures, providing representative test cases with varying geometric complexity. Their geometries are shown in Fig.~\ref{fig:exp1}. The basic targets assess the models' surface current prediction performance across different geometries, whereas the complex targets further evaluate their applicability to complex engineering targets.

All electromagnetic simulations were performed using MoM, with all targets modeled as PECs. The incident field was a linearly polarized plane wave with a FEKO polarization angle of 90° and an amplitude of 1 V/m. The polar angle \(\theta\) is measured from the $z$-axis, while the azimuth angle \(\phi\) is measured from the $x$-axis about the $z$-axis. After simulation, the original triangular meshes generated by FEKO were retained, and their facet centroids were used to construct the target surface point sets. The three-component complex surface current density at each centroid, obtained using MoM, served as the ground-truth label for model training. Its real and imaginary parts were represented by six real-valued channels. 

The experiments cover five datasets used to evaluate surface current prediction for four fixed basic targets, learning from limited incident-angle samples, interpolation at unseen frequencies, prediction for unseen target instances, and prediction on complex targets. Table~\ref{tab:dataset_summary} summarizes the operating frequencies, incident-angle grids, sample counts, and data splits for all five datasets.



\begin{table*}[!t]
\centering
\caption{Dataset Settings and Splits for Surface Current Prediction}
\label{tab:dataset_summary}
\footnotesize
\setlength{\tabcolsep}{5pt}
\renewcommand{\arraystretch}{1.2}

\begin{tabular*}{\textwidth}{@{\extracolsep{\fill}}ccccccc@{}}
\hline
\textbf{Dataset} &
\textbf{Targets} &
\textbf{$f$ (GHz)} &
\textbf{$\theta$ (deg)} &
\textbf{$\phi$ (deg)} &
\textbf{Samples} &
\textbf{Data split (Train/Val/Test)} \\
\hline

Basic four-target &
4 basic targets &
1.0 &
0--90 (10) &
0--90 (1) &
$4 \times 910$ &
$4 \times (728/91/91)$ \\

SLICY few-shot &
SLICY &
1.0 &
0--90 (10) &
0--359 (1) &
3,600 &
2,880 candidates / 360 / 360 \\

Unseen frequency &
SLICY &
1.0--2.9 (0.1) &
0--90 (10) &
0--90 (10) &
$20 \times 100$ &
1,600 / \textemdash{} / 400 \\

Unseen geometry &
4 families $\times$ 20 instances &
1.0 &
0--90 (10) &
0--90 (10) &
$4 \times 20 \times 100$ &
$4 \times$ (1,600 / \textemdash{} / 400) \\

Complex targets &
Airplane and Ship &
0.3 &
0--90 (10) &
0--358 (2) &
$2 \times 1{,}800$ &
$2 \times (1{,}440/180/180)$ \\

\hline
\end{tabular*}

\vspace{2pt}
\parbox{\textwidth}{%
\footnotesize
\textit{Note.} Values in parentheses in the frequency and angle columns denote sampling increments.
}

\end{table*}

For the SLICY few-shot dataset, the training subsets contained 120, 150, 180, 240, 360, or 720 samples. Regular angular sampling used azimuth increments of $30^\circ$, $25^\circ$, $20^\circ$, $15^\circ$, $10^\circ$, and $5^\circ$, respectively. Stratified random sampling selected an equal number of azimuth angles at each polar angle from the training candidate pool. Both sampling strategies were evaluated on the same test set of 360 incident conditions. This test set was fixed across all methods and training-set sizes.

\begin{figure}[!t]
\centering
\includegraphics[width=\columnwidth]{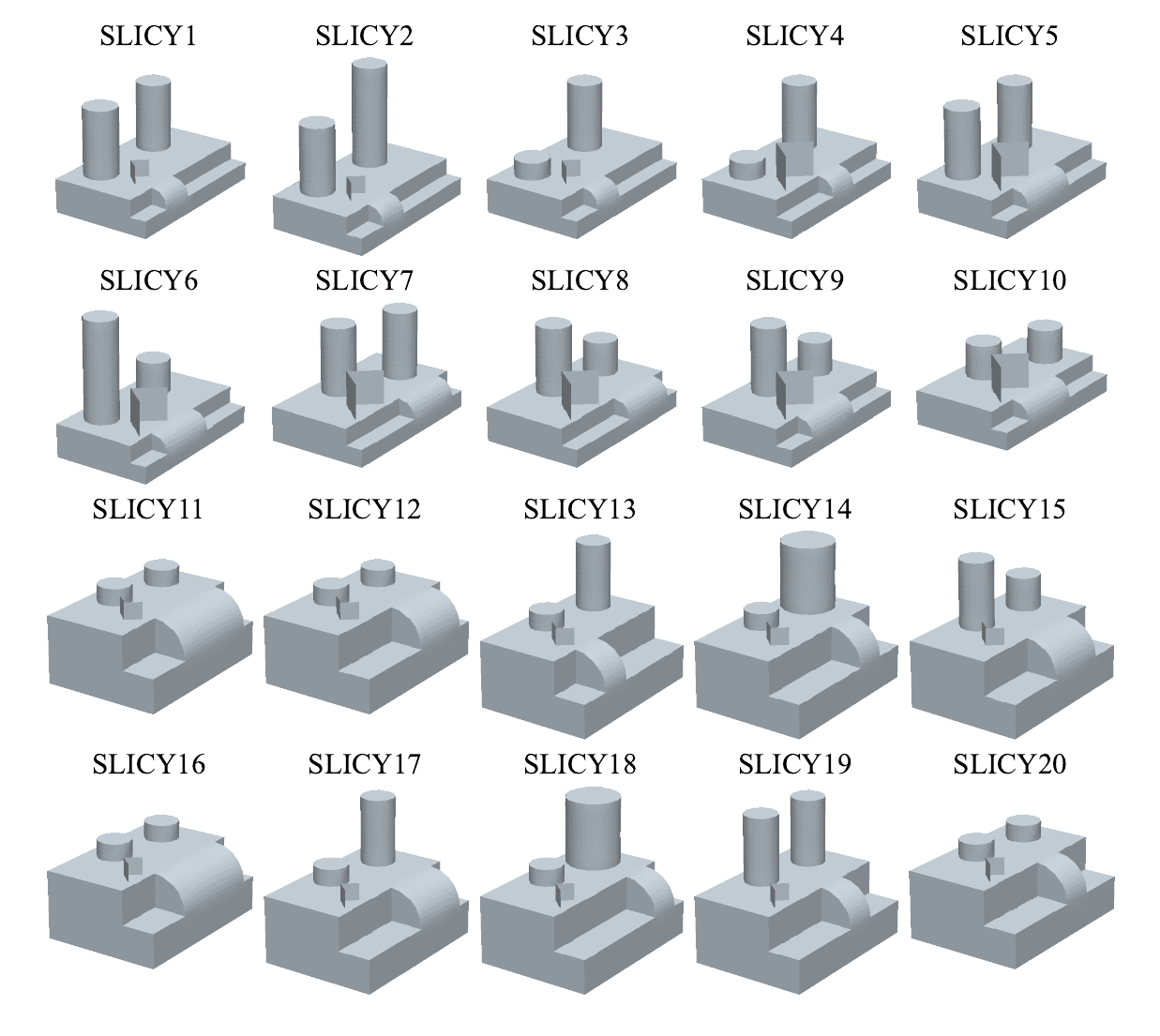}
\caption{Geometric configuration of  SLICY targets.}
\label{fig:exp7_slicy}
\end{figure}

For the unseen-frequency dataset, 1.1, 1.6, 2.1, and 2.8 GHz were held out for testing. For the unseen-geometry dataset, target instances were split within each of the four basic geometry families. All incident conditions for a given instance were assigned to the same split. The spheroid semiaxes varied from 0.2 to 0.5 m. For the conical frustums, the lower-base radius varied from 0.2 to 0.5 m and the height from 0.1 to 0.6 m, with an upper-base radius of 0.2 m. For the hexahedra, the bottom-face length and width varied from 0.2 to 0.5 m and the height from 0.1 to 0.6 m, with both top-face dimensions fixed at 0.2 m. The variable dimensions were sampled at 0.1-m intervals. The SLICY family comprised 20 instances with different local structures and overall dimensions, as shown in Fig.~\ref{fig:exp7_slicy}.

\subsection{Comparison Methods}

To evaluate the proposed method, GeoCLNO was compared with four methods: GI-KANO\cite{liaoyang2025gikano}, GraphSolver\cite{shantao2026graphsolver}, GNOT\cite{haozhongkai2023gnot}, and LinearNO\cite{huwenjie2026linearno}. GI-KANO employs a geometry-informed neural operator with learnable activation functions to predict surface current densities on 3-D PEC targets. GraphSolver is a fully data-driven solver that uses a graph neural network to predict surface currents governed by the CFIE. GNOT is a Transformer-based neural operator that uses heterogeneous normalized attention to handle irregular meshes. In this study, it is used to predict surface current densities on 3-D PEC targets. LinearNO employs low-rank spatial propagation to learn a low-rank operator representation for global mapping and serves as a baseline for evaluating the global low-rank modeling capability of GeoCLNO.

To preserve the original input representations of the baseline models, GI-KANO and GraphSolver retained the configurations used in their respective original papers. GNOT and LinearNO received the same facet-wise physical features, including wavenumber-scaled coordinates of the element centroids ($k_0\mathbf{r}$), unit normal vectors, and the real and imaginary parts of the complex tangential incident electric field ($\mathbf{E}_{t}^{\mathrm{inc}}$). GeoCLNO used the same geometric and excitation information but organized the inputs according to its complex-linear modeling strategy: target geometry and operating frequency were used to generate geometry-conditioned response-operator parameters, whereas the complex tangential incident electric field was directly input to the complex-linear response mapping. All methods predicted the three-component complex surface current density, represented by six real-valued channels corresponding to its real and imaginary parts.

GeoCLNO and the baseline methods were implemented using PyTorch 2.3.0 and evaluated on a single NVIDIA GeForce RTX 3090 GPU with 24 GB of memory. GeoCLNO used a hidden dimension of $H=256$ and $L=6$ operator blocks, with 8 attention heads and a geometric attention rank of $R=64$ per head. The local branch used $K=16$ nearest neighbors, 128 latent channels, and an edge-weight mapping multilayer perceptron (MLP)  with a hidden dimension of 32. Training used the AdamW optimizer for 600 epochs with an initial learning rate of $1\times10^{-3}$.

\subsection{Comparison Results}

\begin{figure}[!t]
\centering
\includegraphics[width=\columnwidth]{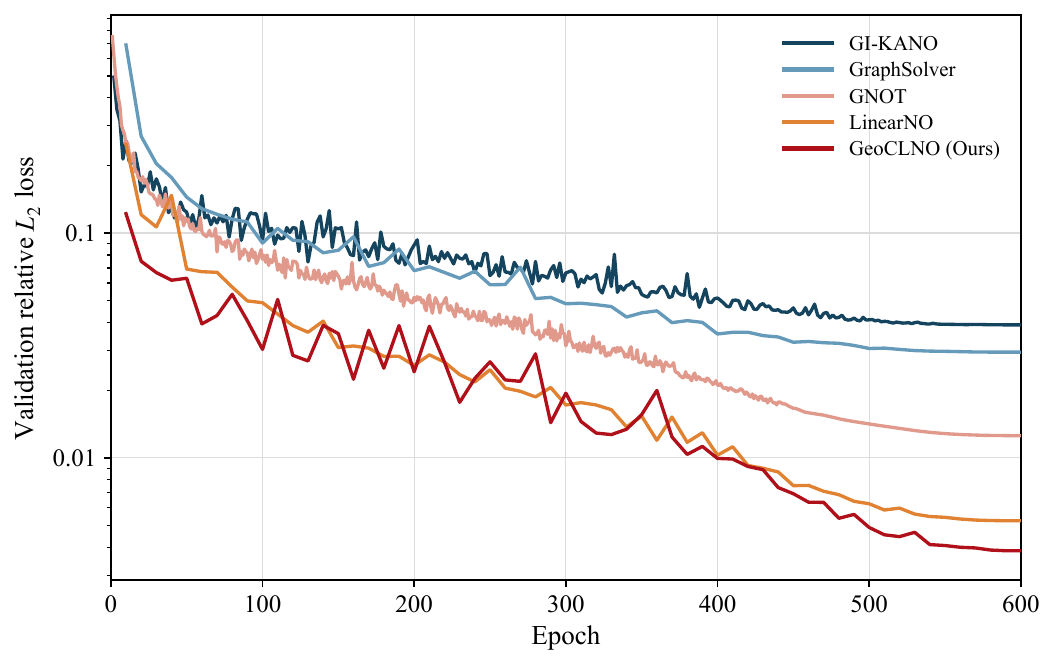}
\caption{Validation convergence curves of different models on the SLICY target.}
\label{fig:exp2_convergence}
\end{figure}

\begin{figure}[!t]
\centering
\includegraphics[width=\columnwidth]{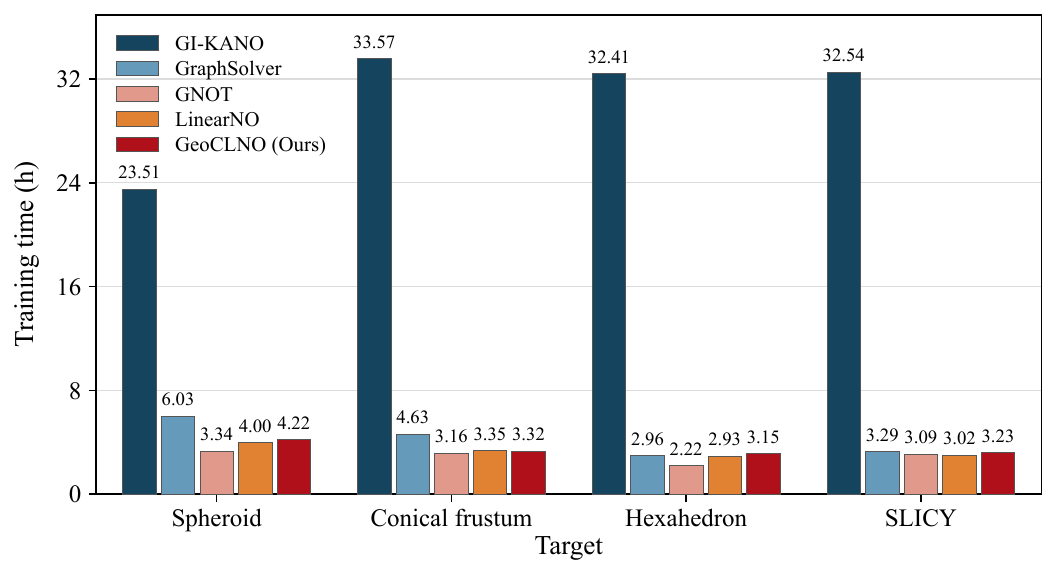}
\caption{Training times of the five models on the four basic targets.}
\label{fig:exp3_time}
\end{figure}

\begin{figure*}[!t]
\centering
\includegraphics[width=\textwidth]{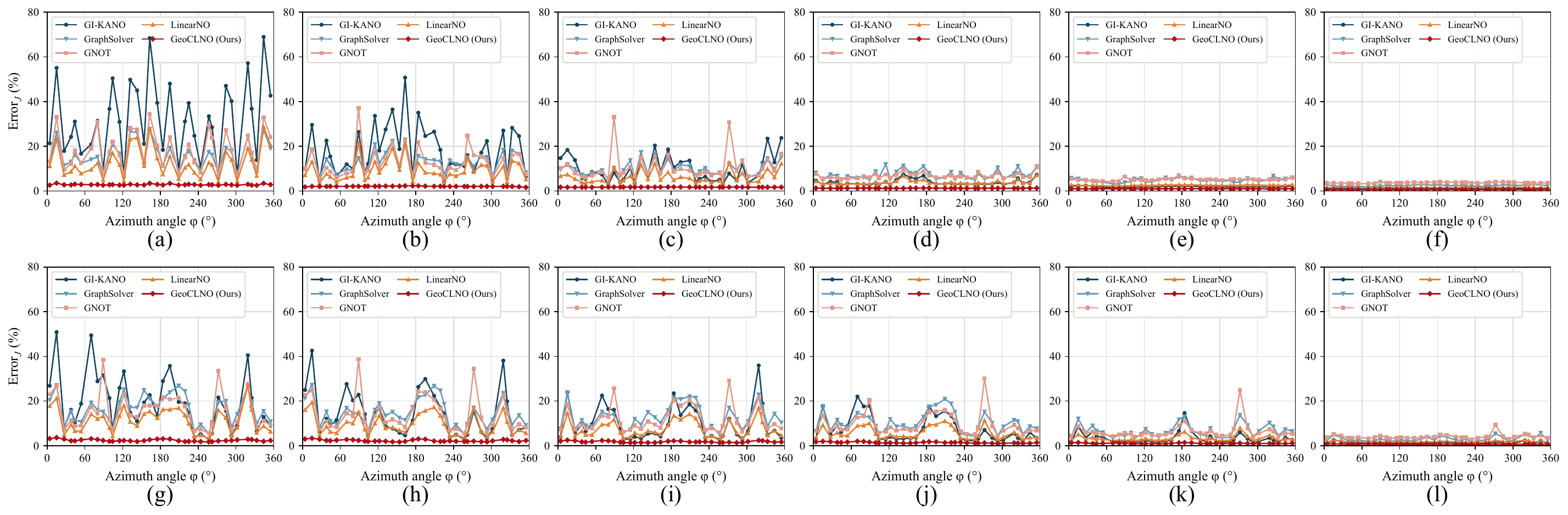}
\caption{$\mathrm{Error}_{J}$ versus $\varphi$ curves of different methods at a fixed incident polar angle of $\theta=40^\circ$: (a)--(f) regular sampling and (g)--(l) stratified random sampling, with $N_{\mathrm{train}}=120$, 150, 180, 240, 360, and 720 from left to right, respectively.}
\label{fig:exp4_error_phi}
\end{figure*}

We evaluate GeoCLNO in two comparative experiments using the datasets summarized in Table~\ref{tab:dataset_summary}. The basic four-target dataset is used to evaluate surface current prediction under unseen combinations of incident angles, and the SLICY few-shot dataset is used to assess prediction accuracy with limited incident-angle training samples.

\subsubsection{Prediction under Unseen Incident Conditions for Basic 3-D PEC Targets}

To assess training efficiency and surface current prediction accuracy at unseen incident angles, we compare the methods on the basic four-target dataset. Fig.~\ref{fig:exp2_convergence} shows the validation error curves of the five methods for the SLICY target over training epochs. The validation errors of all five methods gradually decrease and eventually stabilize as training proceeds. GeoCLNO maintains relatively low validation errors, indicating stable convergence and its ability to learn the electromagnetic response to varying incident excitations under fixed target geometry.

The relative $L_2$ error of the complex surface current density and the root-mean-square error (RMSE) of the RCS were used to quantify prediction accuracy. Let $\mathbf{J}_{\mathrm{MoM}}$ and $\mathbf{J}_{\mathrm{Model}}$ denote the reference surface current density obtained using MoM and the model prediction, respectively. The relative $L_2$ error is defined as
\begin{equation}
\operatorname{Error}_{J}
=
\frac{
\left\|
\mathbf{J}_{\mathrm{MoM}}
-
\mathbf{J}_{\mathrm{Model}}
\right\|_{2}
}{
\left\|
\mathbf{J}_{\mathrm{MoM}}
\right\|_{2}
},
\label{eq:relative_l2_error}
\end{equation}
where $\|\cdot\|_{2}$ denotes the Euclidean norm of the vectorized complex surface current density matrix.

To assess the preservation of far-field scattering characteristics, the RCS RMSE was calculated using the reference and predicted surface current densities. Let $\sigma_{\mathrm{MoM}}^{m}$ and $\sigma_{\mathrm{Model}}^{m}$ denote the RCS values calculated from the reference and predicted currents, respectively, in the $m$th observation direction. The RCS RMSE is defined as
\begin{equation}
\operatorname{Error}_{\mathrm{RCS}}
=
\sqrt{
\frac{1}{M}
\sum_{m=1}^{M}
\left(
\sigma_{\mathrm{MoM}}^{m}
-
\sigma_{\mathrm{Model}}^{m}
\right)^{2}
},
\label{eq:rcs_rmse}
\end{equation}
where $M$ denotes the number of observation directions, and the RCS values are expressed in dBsm.

Table~\ref{tab:basic_targets} summarizes the relative $L_2$ errors of the complex surface current density and the RCS RMSEs for the four target geometries. These results are obtained under the standard training setting with a relatively sufficient number of incident-angle training samples, providing an evaluation of prediction accuracy across different target geometries. GeoCLNO achieves the lowest surface current error on three of the four targets, with an average error of 0.384\%, which is 20\% lower than that of LinearNO (0.480\%). This improvement indicates that local neighborhood correction complements global low-rank propagation, enhancing surface current prediction across different target geometries.

Across the four basic targets, GeoCLNO achieves an average RMSE of 0.0103 dB for the bistatic RCS reconstructed from the predicted surface currents, lower than those of GI-KANO, GraphSolver, and GNOT. LinearNO achieves the lowest average RCS RMSE of 0.0072 dB. In coherent far-field integration, the contributions of complex current errors at different locations can reinforce or cancel one another, affecting the reconstructed RCS.

Fig.~\ref{fig:exp3_time} compares the training times of the five methods across different targets. GI-KANO requires considerably longer training times than the other methods because of its point-cloud queries and more complex geometric representation. In contrast, GeoCLNO incurs slightly higher training costs than some baselines due to its global low-rank and local neighborhood propagation, but its training time remains comparable to those of the other methods. Combined with the prediction accuracy results, these findings indicate that the Global--Local structure improves surface current prediction at a modest computational cost, achieving a favorable balance between prediction accuracy and computational efficiency.


\begin{table}[!t]
\caption{Prediction Accuracy on the Four Basic Targets under Data-Rich Training Conditions}
\label{tab:basic_targets}
\centering
\scriptsize
\setlength{\tabcolsep}{2pt}
\renewcommand{\arraystretch}{1.2}

\resizebox{\columnwidth}{!}{%
\begin{tabular}{
c c
*{4}{>{\centering\arraybackslash}m{0.58in}}
c
}
\hline

\multirow{2}{*}{Method} &
\multirow{2}{*}{Metric} &
\multicolumn{4}{c}{Targets} &
\multirow{2}{*}{Average} \\

\cline{3-6}

& &
\shortstack[c]{Conical\\frustum} &
Spheroid &
Hexahedron &
SLICY &
\\

\hline

GI-KANO\cite{liaoyang2025gikano} &
\multirow{5}{*}{\shortstack[c]{$\mathrm{Error}_{J}$\\(\%)}} &
13.461 & 12.686 & 3.182 & 3.288 & 8.154 \\

GraphSolver\cite{shantao2026graphsolver} & &
1.952 & 1.559 & 3.492 & 3.059 & 2.516 \\

GNOT\cite{haozhongkai2023gnot} & &
1.452 & 1.301 & 0.415 & 1.311 & 1.119 \\

LinearNO\cite{huwenjie2026linearno} & &
\underline{0.412} & \underline{0.750} &
\textbf{0.204} & \underline{0.554} &
\underline{0.480} \\

\textbf{GeoCLNO (Ours)} & &
\textbf{0.349} & \textbf{0.548} &
\underline{0.231} & \textbf{0.407} &
\textbf{0.384} \\

\hline

GI-KANO\cite{liaoyang2025gikano} &
\multirow{5}{*}{\shortstack[c]{$\mathrm{Error}_{\mathrm{RCS}}$\\(dB)}} &
0.3191 & 0.3288 & 0.2273 & 0.2536 & 0.2822 \\

GraphSolver\cite{shantao2026graphsolver} & &
0.0655 & 0.0364 & 0.0916 & 0.1195 & 0.0782 \\

GNOT\cite{haozhongkai2023gnot} & &
0.0195 & 0.0161 & 0.0095 & 0.0310 & 0.0190 \\

LinearNO\cite{huwenjie2026linearno} & &
\textbf{0.0075} & \textbf{0.0079} &
\textbf{0.0038} & \textbf{0.0098} &
\textbf{0.0072} \\

\textbf{GeoCLNO (Ours)} & &
\underline{0.0119} & \underline{0.0115} &
\underline{0.0073} & \underline{0.0104} &
\underline{0.0103} \\

\hline
\end{tabular}%
}
\end{table}


\begin{table}[!t]
\caption{Prediction Accuracy on Few-Shot Incident-Angle Dataset}
\label{tab:fewshot}
\centering
\tiny
\setlength{\tabcolsep}{1.5pt}
\renewcommand{\arraystretch}{1.25}

\resizebox{\columnwidth}{!}{%
\begin{tabular}{ccccccccc}
\hline
\multirow{2}{*}{Sampling} &
\multirow{2}{*}{Method} &
\multirow{2}{*}{Metric} &
\multicolumn{6}{c}{Training samples} \\
\cline{4-9}
& & & 120 & 150 & 180 & 240 & 360 & 720 \\
\hline

\multirow{10}{*}{\shortstack{Regular}}
& GI-KANO\cite{liaoyang2025gikano} &
\multirow{5}{*}{\shortstack[c]{Error$_J$\\(\%)}} &
34.875 & 24.874 & 16.855 & 6.243 & \underline{2.355} & \underline{1.090} \\

& GraphSolver\cite{shantao2026graphsolver} & &
17.752 & 14.772 & 12.173 & 8.290 & 5.350 & 2.541 \\

& GNOT\cite{haozhongkai2023gnot} & &
19.941 & 15.248 & 12.865 & 7.728 & 5.413 & 3.753 \\

& LinearNO\cite{huwenjie2026linearno} & &
\underline{15.749} & \underline{11.898} & \underline{8.762} & \underline{4.712} & 2.804 & 1.650 \\

& \textbf{GeoCLNO (Ours)} & &
\textbf{4.644} & \textbf{2.548} & \textbf{1.953} &
\textbf{1.402} & \textbf{1.136} & \textbf{0.704} \\

\cline{2-9}

& GI-KANO\cite{liaoyang2025gikano} &
\multirow{5}{*}{\shortstack[c]{Error$_{\mathrm{RCS}}$\\(dB)}} &
2.398 & 1.791 & 1.399 & 0.517 & 0.1409 & \underline{0.019} \\

& GraphSolver\cite{shantao2026graphsolver} & &
1.274 & 1.080 & 0.890 & 0.549 & 0.310 & 0.126 \\

& GNOT\cite{haozhongkai2023gnot} & &
1.217 & 0.819 & 0.691 & 0.365 & 0.1407 & 0.081 \\

& LinearNO\cite{huwenjie2026linearno} & &
\underline{1.147} & \underline{0.815} & \underline{0.619} & \underline{0.297} & \underline{0.088} & 0.026 \\

& \textbf{GeoCLNO (Ours)} & &
\textbf{0.328} & \textbf{0.102} & \textbf{0.042} &
\textbf{0.032} & \textbf{0.026} & \textbf{0.017} \\

\hline

\multirow{10}{*}{\shortstack{Random}}
& GI-KANO\cite{liaoyang2025gikano} &
\multirow{5}{*}{\shortstack[c]{Error$_J$\\(\%)}} &
26.334 & 19.933 & 15.732 & 10.023 & 4.514 & \underline{1.496} \\

& GraphSolver\cite{shantao2026graphsolver} & &
18.315 & 16.381 & 14.469 & 11.237 & 7.335 & 3.403 \\

& GNOT\cite{haozhongkai2023gnot} & &
17.803 & 15.324 & 13.284 & 10.153 & 6.473 & 4.173 \\

& LinearNO\cite{huwenjie2026linearno} & &
\underline{13.458} & \underline{10.937} & \underline{8.978} &
\underline{6.177} & \underline{3.631} & 1.967 \\

& \textbf{GeoCLNO (Ours)} & &
\textbf{3.151} & \textbf{2.777} & \textbf{2.228} &
\textbf{1.678} & \textbf{1.249} & \textbf{0.778} \\

\cline{2-9}

& GI-KANO\cite{liaoyang2025gikano} &
\multirow{5}{*}{\shortstack[c]{Error$_{\mathrm{RCS}}$\\(dB)}} &
2.325 & 1.673 & 1.352 & 0.999 & 0.359 & 0.082 \\

& GraphSolver\cite{shantao2026graphsolver} & &
1.339 & 1.196 & 1.164 & 0.878 & 0.544 & 0.226 \\

& GNOT\cite{haozhongkai2023gnot} & &
1.224 & 0.906 & 0.799 & 0.499 & 0.256 & 0.113 \\

& LinearNO\cite{huwenjie2026linearno} & &
\underline{0.991} & \underline{0.756} & \underline{0.649} &
\underline{0.370} & \underline{0.185} & \underline{0.047} \\

& \textbf{GeoCLNO (Ours)} & &
\textbf{0.112} & \textbf{0.085} & \textbf{0.077} &
\textbf{0.056} & \textbf{0.040} & \textbf{0.022} \\

\hline
\end{tabular}%
}
\end{table}

\begin{figure*}[!t]
\centering
\includegraphics[width=\textwidth]{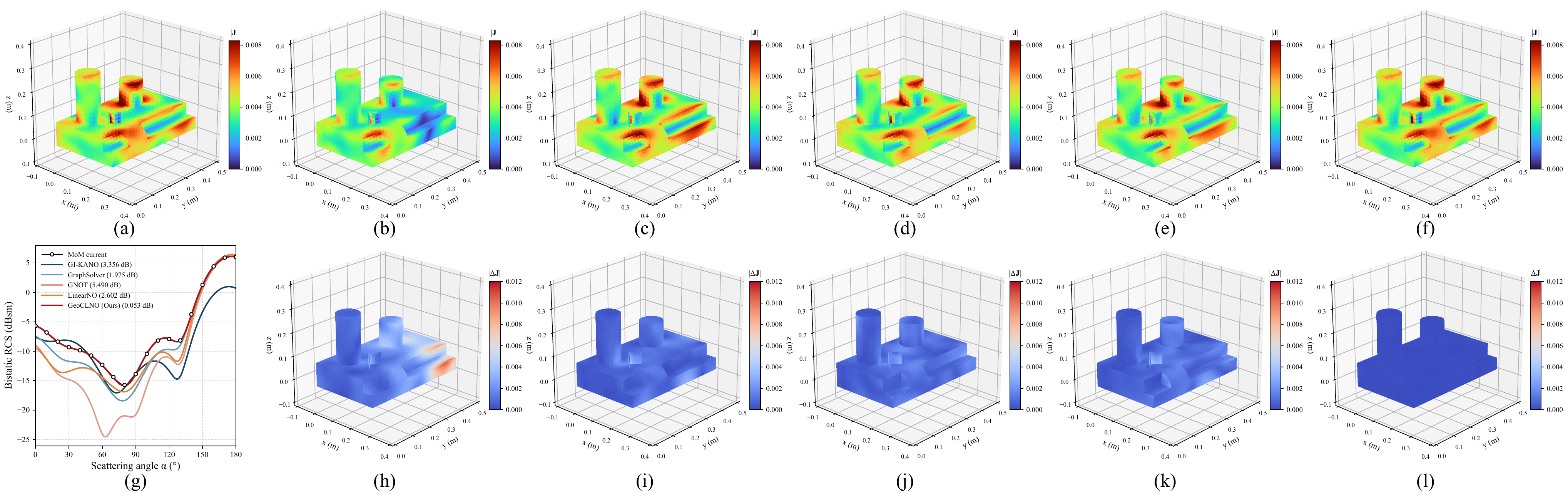}
\caption{Surface current distributions predicted by different methods and the corresponding bistatic RCS curves under a representative test condition. (a) MoM surface current; (b) GI-KANO prediction, $\mathrm{Error}_{J}=68.928\%$; (c) GraphSolver prediction, $\mathrm{Error}_{J}=27.402\%$; (d) GNOT prediction, $\mathrm{Error}_{J}=32.996\%$; (e) LinearNO prediction, $\mathrm{Error}_{J}=28.682\%$; (f) GeoCLNO prediction, $\mathrm{Error}_{J}=3.399\%$; (g) bistatic RCS; (h) GI-KANO current absolute error; (i) GraphSolver current absolute error; (j) GNOT current absolute error; (k) LinearNO current absolute error; (l) GeoCLNO current absolute error.}
\label{fig:exp5_current_rcs}
\end{figure*}

\subsubsection{Learning with Limited Incident-Angle Samples}

To evaluate model performance under limited incident-angle training conditions, we compare the surface current prediction accuracy of different methods on the SLICY few-shot dataset across training set sizes under regular angular sampling and stratified random sampling. Table~\ref{tab:fewshot} summarizes the prediction results for different training set sizes. As the number of training samples increases, the prediction errors of all methods decrease, indicating that broader incident-direction coverage improves the learning of angle-dependent responses. GeoCLNO achieves the lowest errors across all training set sizes and both sampling strategies. With only 120 training samples, GeoCLNO achieves relative $L_2$ errors of 4.644\% under regular angular sampling and 3.151\% under stratified random sampling, with a mean of 3.898\%. The corresponding LinearNO errors are 15.749\% and 13.458\%, giving relative reductions of 70.5\% and 76.6\%, respectively. Averaging the two reductions before rounding yields 73.5\%. The bistatic RCS reconstructed from the predicted currents has a mean RMSE of 0.22 dB across the two strategies, 0.849 dB lower than that of LinearNO. The gap in current prediction error narrows as the training set grows, with the largest gains observed when training samples are scarce.

Fig.~\ref{fig:exp4_error_phi} shows the relative $L_2$ errors across unseen azimuth angles at a fixed incident polar angle ($\theta_i=40^\circ$) for different training set sizes and sampling strategies. Since only limited incident directions are available during training, each method must predict surface currents under unseen incidence conditions based on the learned response relationships. GeoCLNO maintains relatively low errors across different azimuth angles, with smaller error fluctuations across training set sizes than the other methods, indicating higher sample efficiency under limited incident-angle training conditions.

Fig.~\ref{fig:exp5_current_rcs} shows the predicted surface current density distributions and corresponding RCS curves of different methods for a representative test case ($\theta_i=40^\circ$,
$\phi_i=344^\circ$), using only 120 training samples selected by regular angular sampling. The bistatic RCS curves are computed by applying the same far-field integration to the MoM reference currents and the predicted currents. Compared with the other methods, GeoCLNO produces a surface current distribution that agrees more closely with the MoM reference solution, with a relative $L_2$ error of only 3.399\%. It also captures the trend of the RCS curve, with an RCS RMSE of 0.053 dB. These results demonstrate that GeoCLNO can accurately predict surface current density while preserving the far-field scattering characteristics under limited incident-angle training conditions.

\begin{figure*}[!t]
\centering
\includegraphics[width=\textwidth]{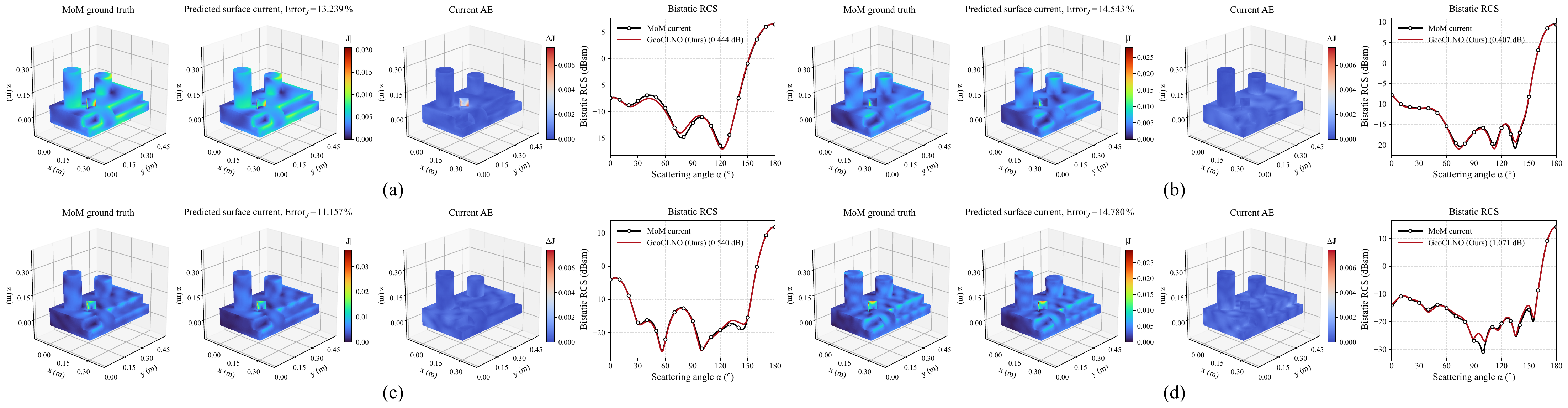}
\caption{Surface current predictions and bistatic RCS comparisons for the SLICY target at four unseen frequencies. (a) $f=1.1$ GHz; (b) $f=1.6$ GHz; (c) $f=2.1$ GHz; (d) $f=2.8$ GHz. Each group shows the MoM ground truth, predicted surface current, current absolute error (AE), and bistatic RCS.}
\label{fig:exp6_unseen_frequency}
\end{figure*}

\begin{figure*}[!t]
\centering
\includegraphics[width=\textwidth]{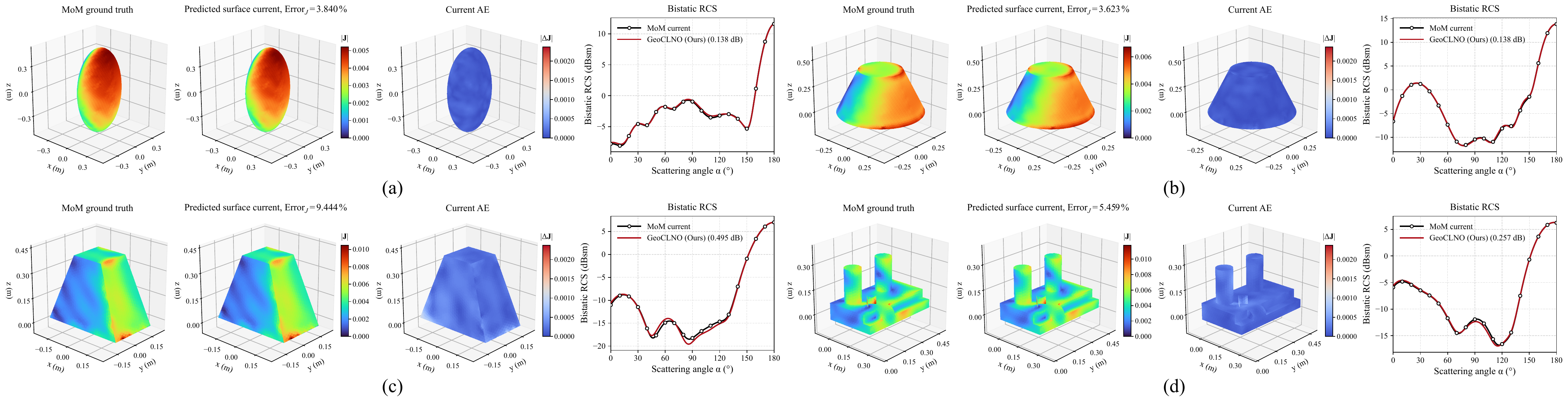}
\caption{Surface current predictions and bistatic RCS comparisons for four representative unseen target geometries. (a) Spheroid; (b) Conical frustum; (c) Hexahedron; (d) SLICY. Each group shows the MoM ground truth, predicted surface current, current absolute error, and bistatic RCS.}
\label{fig:exp8_unseen_geometry}
\end{figure*}

\subsection{Ablation Experiments}

To investigate the effects of the Global--Local Operator and the complex linearity constraint on surface current prediction, two ablation studies were conducted: one on the spatial propagation structure and the other on complex linearity. Except for the components under investigation, all other network architectures, training strategies, and data splits were kept unchanged.

\subsubsection{Ablation of the Global--Local Spatial Propagation Structure}

To evaluate the contributions of global low-rank propagation and local neighborhood propagation, three configurations were first compared: Global-only, containing only the global low-rank module; Local-only, containing only the local neighborhood module; and GeoCLNO with the complete Global--Local Operator. To further investigate the effect of propagation order, Local--Global and parallel Global+Local configurations were additionally evaluated. The three combined configurations had the same number of parameters and were trained for 600 epochs under identical settings. We evaluate all spatial propagation configurations on the basic four-target dataset.

Table~\ref{tab:global_local_ablation} reports the relative $L_2$ errors of surface current density under different spatial propagation configurations. GeoCLNO achieves the lowest average error of 0.384\%, reducing the errors of Global-only and Local-only by 51.9\% and 93.2\%, respectively. This demonstrates the complementary roles of global propagation in capturing nonlocal electromagnetic coupling and local neighborhood correction in refining local current variations.

Among the combined configurations, Global--Local achieves the lowest average error (0.384\%), compared with 0.390\% for Local--Global and 0.419\% for parallel fusion. Although Local--Global performs better on Hexahedron and SLICY, Global--Local achieves lower errors on Spheroid and Conical frustum. The parallel configuration performs worse than both sequential configurations across all four targets, supporting the adopted Global--Local propagation strategy.



\begin{table}[!t]
\caption{Ablation Results of the Global--Local Operator \\ ($\mathrm{Error}_{J}$, \%)}
\label{tab:global_local_ablation}
\centering
\scriptsize
\setlength{\tabcolsep}{1pt}
\renewcommand{\arraystretch}{1.2}

\resizebox{\columnwidth}{!}{%
\begin{tabular}{
>{\centering\arraybackslash}m{0.95in}
*{4}{>{\centering\arraybackslash}m{0.58in}}
c
}
\hline

\multirow{2}{*}{Method} &
\multicolumn{4}{c}{Targets} &
\multirow{2}{*}{Average} \\

\cline{2-5}

& Spheroid &
\shortstack[c]{Conical\\frustum} &
Hexahedron &
SLICY &
\\

\hline

Global-only
& 1.463 & 0.716 & 0.397 & 0.617 & 0.798 \\

Local-only
& 5.184 & 5.564 & 3.399 & 8.433 & 5.645 \\

Local$\rightarrow$Global
& \underline{0.589} & \underline{0.364}
& \textbf{0.226} & \textbf{0.381}
& \underline{0.390} \\

\shortstack[c]{Global+Local (parallel)}
& 0.625 & 0.390 & 0.243 & 0.419 & 0.419 \\

\textbf{GeoCLNO (Ours)}
& \textbf{0.548} & \textbf{0.349}
& \underline{0.231} & \underline{0.407}
& \textbf{0.384} \\

\hline
\end{tabular}%
}

\vspace{1mm}
\begin{minipage}{\columnwidth}
\scriptsize
\textit{Note:} GeoCLNO (Ours) corresponds to the Global$\rightarrow$Local configuration.
\end{minipage}

\end{table}

\subsubsection{Ablation of the Complex Linearity Constraint}

To isolate the effect of the complex linearity constraint under limited incident-angle training conditions, GeoCLNO was compared with a parameter-matched nonlinear model. Both models used the same Geometry Encoder and Global--Local Operator and had the same number of parameters; they differed only in whether the propagation process preserved complex linearity. The experiments were conducted using the SLICY few-shot dataset.

Table~\ref{tab:complex_linearity_ablation} reports the prediction results for different training set sizes and sampling strategies. The prediction errors of both models decrease as the number of training samples increases, while GeoCLNO consistently achieves lower errors across all training sizes and both sampling strategies. With only 120 training samples, GeoCLNO achieves relative $L_2$ errors of 4.644\% and 3.151\% under regular angular sampling and stratified random sampling, respectively, representing reductions of 61.1\% and 70.5\% compared with the nonlinear model. Although the performance gap narrows with increasing training set size, GeoCLNO maintains a consistent advantage. These results demonstrate that the complex linearity constraint reduces the need to repeatedly learn the response mappings for different incident conditions, improving prediction performance with limited training samples.

To further examine complex linearity consistency in the implemented network, six trained models were selected from the SLICY few-shot dataset, corresponding to training set sizes of 120, 240, and 720 under both regular angular sampling and stratified random sampling. For each model, the target geometry, operating frequency, and network parameters were fixed, while only the complex tangential incident electric field was varied. Four tests were performed: complex-weighted superposition with random complex coefficients, zero input, amplitude homogeneity, and global phase rotation, to examine additivity, the zero-input property, amplitude homogeneity, and global phase equivariance, respectively. In the phase-rotation test, $\beta$ denotes the global phase rotation angle, and $q$ indexes the phase steps of $\pi/12$ rad. Sixteen incident fields were used for the amplitude homogeneity and phase-rotation tests, while 200 pairs of incident fields were used for the complex-weighted superposition test.

The relative consistency errors were calculated by comparing the direct model predictions with the corresponding current outputs obtained through algebraic transformations. The results are presented in Table~\ref{tab:complex_linearity_consistency}. The zero-input response is exactly zero, while the mean relative consistency errors of the other three tests are all below $5\times10^{-7}$, with a maximum error of only $7.0894\times10^{-7}$. These results demonstrate that the implemented network maintains good complex linearity consistency.



\begin{table}[!t]
\caption{Ablation Results of the Complex Linearity Constraint ($\mathrm{Error}_{J}$, \%)}
\label{tab:complex_linearity_ablation}
\centering
\tiny
\setlength{\tabcolsep}{2pt}
\renewcommand{\arraystretch}{1.15}

\resizebox{0.95\columnwidth}{!}{%
\begin{tabular}{cc*{6}{c}}
\hline
\multirow{2}{*}{Model} &
\multirow{2}{*}{Sampling} &
\multicolumn{6}{c}{Training samples} \\
\cline{3-8}
& & 120 & 150 & 180 & 240 & 360 & 720 \\
\hline

\multirow{2}{*}{Nonlinear model}
& Random &
10.679 & 7.945 & 6.633 & 4.496 & 2.724 & 1.436 \\

& Regular &
11.938 & 7.761 & 6.237 & 3.154 & 1.913 & 1.103 \\

\hline

\multirow{2}{*}{\textbf{GeoCLNO (Ours)}}
& Random &
\textbf{3.151} & \textbf{2.777} & \textbf{2.228} &
\textbf{1.678} & \textbf{1.249} & \textbf{0.778} \\

& Regular &
\textbf{4.644} & \textbf{2.548} & \textbf{1.953} &
\textbf{1.402} & \textbf{1.136} & \textbf{0.704} \\

\hline
\end{tabular}%
}
\end{table}


\begin{table}[!t]
\caption{Verification Results of Complex Linearity Consistency of GeoCLNO}
\label{tab:complex_linearity_consistency}
\centering
\scriptsize
\setlength{\tabcolsep}{2pt}
\renewcommand{\arraystretch}{1.4}

\resizebox{\columnwidth}{!}{%
\begin{tabular}{cccc}
\hline
Validation property &
Test condition &
Mean error  &
Maximum error  \\
\hline

Additivity &
Random complex coefficients $(\xi_1,\xi_2)$ &
$3.7088\times10^{-7}$ &
$6.5877\times10^{-7}$ \\

Zero-input property &
$\mathbf{E}_t^{\mathrm{inc}}=\mathbf{0}$ &
0 & 0 \\

Amplitude homogeneity &
$c\in\{0.1,0.3,3,10\}$ &
$4.7143\times10^{-7}$ &
$7.0415\times10^{-7}$ \\

Global phase equivariance &
$\beta=q\pi/12$ &
$4.1038\times10^{-7}$ &
$7.0894\times10^{-7}$ \\

\hline
\end{tabular}%
}

\vspace{2pt}
\parbox{\columnwidth}{
\scriptsize
\raggedright
\textit{Note:} The errors represent complex linearity consistency residuals rather than prediction errors relative to the MoM reference solution.
}
\end{table}

\subsection{Unseen-Frequency Evaluation}

To evaluate GeoCLNO's interpolation capability at unseen operating frequencies within the training frequency band, we use the unseen-frequency dataset to evaluate surface current prediction at frequencies within the training range that were unseen during training. For the 400 test samples at unseen frequencies, GeoCLNO achieves an average relative $L_2$ error of 13.015\% for the surface current density and an overall bistatic RCS RMSE of 0.683 dB. Fig.~\ref{fig:exp6_unseen_frequency} shows the predicted surface current distributions, their absolute error distributions, and the corresponding bistatic RCS curves at four unseen frequencies for $\theta=50^\circ$ and $\phi=40^\circ$. GeoCLNO reproduces the main spatial patterns of the surface current and captures local current enhancements as the frequency varies. Its reconstructed bistatic RCS curves agree with the MoM results in their overall trends and major peak locations, although deviations remain at some observation angles. These results demonstrate GeoCLNO's interpolation capability at unseen frequencies within the training frequency band.

\subsection{Unseen-Geometry Evaluation}

\begin{figure*}[!t]
\centering
\includegraphics[width=\textwidth]{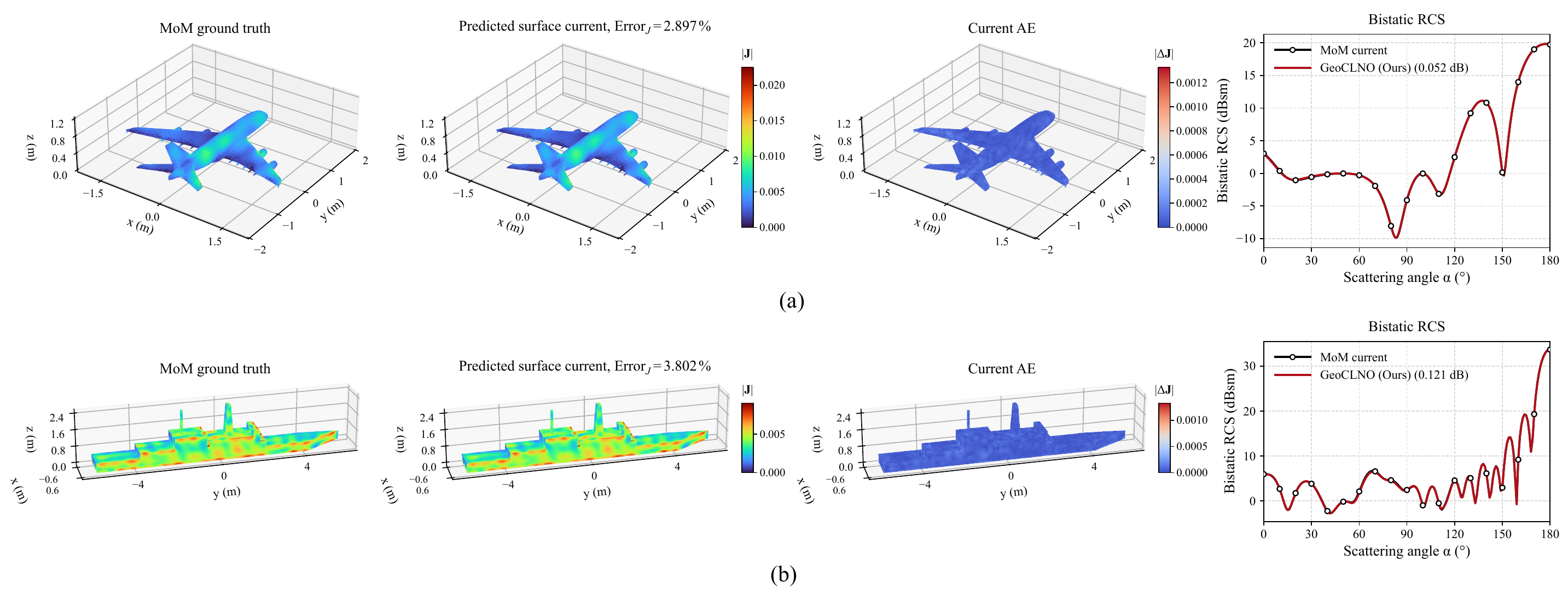}
\caption{Surface current predictions and bistatic RCS comparisons for two complex 3-D targets. (a) Airplane; (b) Ship. Each group shows the MoM ground truth, predicted surface current, current absolute error, and bistatic RCS.}
\label{fig:exp9_complex_targets}
\end{figure*}

To evaluate GeoCLNO's generalization capability to unseen target geometries, we train a separate model for each geometry family in the unseen-geometry dataset and evaluate it on previously unseen instances from the same family. Table~\ref{tab:unseen_targets} reports GeoCLNO's prediction results across the unseen instances from the four geometry families. The average relative $L_2$ error and bistatic RCS RMSE are 8.516\% and 0.490 dB, respectively. The Conical frustum and Spheroid families yield relatively low surface current errors of 5.664\% and 5.690\%, respectively, whereas the Hexahedron family exhibits a higher error of 12.180\%. These results demonstrate that GeoCLNO can generalize the learned geometry–electromagnetic response relationships to unseen target instances within each geometry family.

Fig.~\ref{fig:exp8_unseen_geometry} shows the predicted surface current distributions, absolute error distributions, and corresponding bistatic RCS curves for four representative unseen targets at $\theta=50^\circ$ and $\phi=40^\circ$. These visualizations correspond to representative individual samples. GeoCLNO reproduces the main surface current distributions, while its reconstructed bistatic RCS curves agree well with the MoM results in terms of the major characteristics. These results further demonstrate its ability to reconstruct surface currents and preserve the corresponding bistatic RCS characteristics.


\begin{table}[!t]
\caption{Prediction Accuracy on Unseen Targets}
\label{tab:unseen_targets}
\centering
\scriptsize
\setlength{\tabcolsep}{3pt}
\renewcommand{\arraystretch}{1.30}

\begin{tabular}{lccccc}
\hline
Metric &
Spheroid &
\shortstack[c]{Conical frustum} &
Hexahedron &
SLICY &
Average \\
\hline

$\mathrm{Error}_{J}$ (\%) &
5.690 & 5.664 & 12.180 & 10.531 &
\textbf{8.516} \\

$\mathrm{Error}_{\mathrm{RCS}}$ (dB) &
0.310 & 0.343 & 0.727 & 0.582 &
\textbf{0.490} \\

\hline
\end{tabular}
\end{table}

\subsection{Evaluation on Complex 3-D Targets}

To further assess GeoCLNO's applicability to complex engineering targets, we evaluate its surface current prediction on the Complex-Target Dataset under unseen incident conditions. For Airplane and Ship, comprising 12354 and 7309 triangular facets, respectively, the relative $L_2$ errors of the surface current density are 2.692\% and 4.324\%, with corresponding bistatic RCS RMSEs of 0.105 and 0.311 dB. These results demonstrate that GeoCLNO maintains accurate surface current prediction and reconstruction of scattering characteristics for targets with complex geometries and large meshes.

Fig.~\ref{fig:exp9_complex_targets} shows the predicted surface current distributions, absolute error distributions, and corresponding bistatic RCS curves for both targets under a representative incident condition ($\theta_i=50^\circ$, $\varphi_i=40^\circ$). These visualizations correspond to individual incident cases. GeoCLNO reproduces the main surface current distributions, while its reconstructed bistatic RCS curves agree well with the MoM results in their overall trends and major scattering characteristics. These results further demonstrate its applicability to complex engineering targets.

To evaluate online computational efficiency, GeoCLNO was compared with the MoM and multilevel fast multipole method (MLFMM) solvers in FEKO. The computing platform comprised an Intel Core i7-14700KF CPU and an NVIDIA GeForce RTX 3090 GPU. MoM and MLFMM were executed on the CPU, whereas GeoCLNO inference was performed on the GPU. Table~\ref{tab:computational_time} reports the computational times of the three methods. GeoCLNO requires only 0.0485 and 0.0295 s per prediction for Airplane and Ship, respectively, achieving speedups of approximately 232.9$\times$ and 33.1$\times$ over MLFMM. This advantage stems primarily from parallel GPU inference and direct surface current prediction, which avoids impedance matrix assembly and matrix equation solving during online prediction. Note that this comparison considers only online computational time after training and excludes the training cost of GeoCLNO.


\begin{table}[!t]
\caption{Computational Time Comparison for Complex 3-D Targets}
\label{tab:computational_time}
\centering
\scriptsize
\setlength{\tabcolsep}{0.8pt}
\renewcommand{\arraystretch}{1.4}

\begin{tabular}{
@{}
>{\centering\arraybackslash}m{0.80in}
>{\centering\arraybackslash}m{0.40in}
>{\centering\arraybackslash}m{0.40in}
>{\centering\arraybackslash}m{0.60in}
>{\centering\arraybackslash}m{0.58in}
>{\centering\arraybackslash}m{0.52in}
@{}
}
\hline

Method &
Target &
Facets &
Assembly (s) &
Solution (s) &
Total (s) \\

\hline

MoM &
\multirow{3}{0.40in}{\centering Airplane} &
\multirow{3}{0.40in}{\centering 12354} &
49.891 & 33.598 & 83.489 \\

MLFMM & & &
-- & 11.290 & 11.290 \\

\textbf{GeoCLNO (Ours)} & & &
-- & 0.0485 & \textbf{0.0485} \\

\hline

MoM &
\multirow{3}{0.40in}{\centering Ship} &
\multirow{3}{0.40in}{\centering 7309} &
13.955 & 6.016 & 19.971 \\

MLFMM & & &
-- & 0.975 & 0.975 \\

\textbf{GeoCLNO (Ours)} & & &
-- & 0.0295 & \textbf{0.0295} \\

\hline
\end{tabular}
\end{table}

\section{Conclusion}
\label{sec:conclusion}

This article proposes a Geometry-Conditioned Complex-Linear Neural Operator (GeoCLNO) for surface current prediction of 3-D PEC targets. Its geometry-conditioned response operator learning method exploits the conditional complex-linear structure of the EFIE by separating the generation of response operator parameters determined by target geometry and operating frequency from excitation-driven complex-linear propagation, reducing the need for dense incident-condition sampling during training. Its geometry-conditioned complex-linear spatial operator sequentially applies global low-rank propagation and local neighborhood difference-based correction to capture nonlocal electromagnetic coupling and local current variations while controlling spatial interaction costs and preserving complex linearity. Numerical experiments demonstrate that GeoCLNO predicts surface current densities at unseen operating frequencies, on unseen target instances from geometry families represented in training, and under unseen incident conditions for two complex engineering targets. In few-shot experiments on the SLICY target with only 120 training samples, GeoCLNO achieves an average relative $L_2$ error of 3.898\% in predicting surface current density across two sampling strategies, with an average error reduction of 73.5\% relative to LinearNO. Future work will extend GeoCLNO to dielectric and composite-material targets by modeling physical response structures under different material conditions and investigate its applicability to more complex geometries, broadband electromagnetic responses, and different mesh resolutions. Furthermore, the predicted surface currents will be explored for multi-condition electromagnetic scattering data generation and their integration into SAR/ISAR simulation workflows, particularly for multi-aspect ISAR dataset construction.


\bibliographystyle{IEEEtran}
\bibliography{refs}

\begin{IEEEbiography}[{\includegraphics[width=1in,height=1.25in,clip,keepaspectratio]{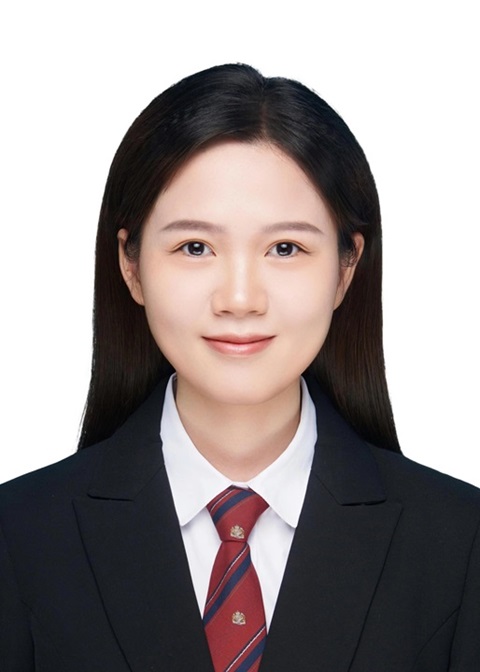}}]{Ya-Ting Zhou} is currently working toward the Ph.D. degree in control science and engineering with the College of Information Science and Technology, Beijing University of Chemical Technology, Beijing, China. Her research interests include SAR simulation and intelligent computational electromagnetics.
\end{IEEEbiography}
\vspace{-10 mm}
\begin{IEEEbiography}[{\includegraphics[width=1in,height=1.25in,clip,keepaspectratio]{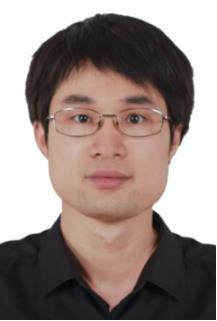}}]{Yongsheng Zhou}(Member, IEEE) received the B.E. degree in communication engineering from Beijing Information Science and Technology University, Beijing, China, in 2005, and the Ph.D. degree in signal and information processing from the Institute of Electronics, Chinese Academy of Sciences, Beijing, in 2010. From 2010 to 2019, he was with the Academy of Opto-Electronics, Chinese Academy of Sciences and is currently a Professor of electronic and information engineering with the College of Information Science and Technology, Beijing University of Chemical Technology, Beijing. His research interests include SAR radiometric calibration, SAR target detection and recognition, and remote sensing image processing. 
\end{IEEEbiography}
\vspace{-10 mm}
\begin{IEEEbiography}[{\includegraphics[width=1in,height=1.25in,clip,keepaspectratio]{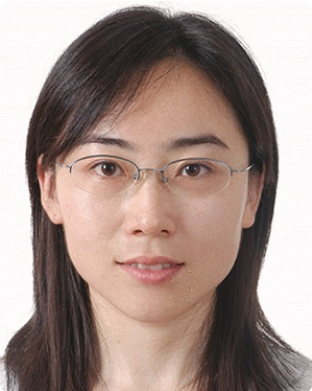}}]{Bing Han} (Member, IEEE) received the B.S. degree in engineering from Beihang University, Beijing, China, in 2003 and the Ph.D. degree in signal processing and information science from the Graduate University of Chinese Academy of Sciences, Beijing, China, in 2008. Since 2008, she has been with the Institute of Electronics, Chinese Academy of Sciences, Beijing, China. She is currently a Researcher with the Aerospace Information Research Institute, Chinese Academy of Sciences. Her research focuses on synthetic aperture radar, advanced synthetic aperture radar (SAR) signal processing technology, and remote sensing.
\end{IEEEbiography}
\vspace{-10 mm}
\begin{IEEEbiography}[{\includegraphics[width=1in,height=1.25in,clip,keepaspectratio]{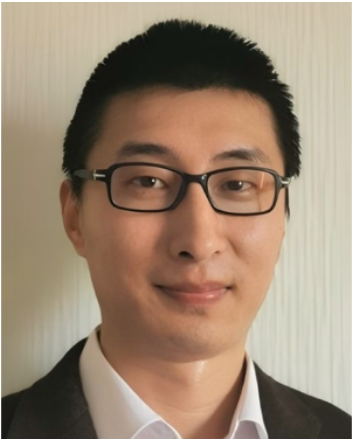}}]{Ming Jin} (Member, IEEE) received the B.S. and Ph.D. degrees from Beihang University (BUAA), Beijing, China, in 2007 and 2013, respectively. He is currently an Associate Professor with the College of Information Science and Technology, Beijing University of Chemical Technology (BUCT), Beijing. His research interests include microwave radiometer calibration, near-field temperature transfer, and computational electromagnetics.
\end{IEEEbiography}
\vspace{-10 mm} 
\begin{IEEEbiography}[{\includegraphics[width=1in,height=1.25in,clip,keepaspectratio]{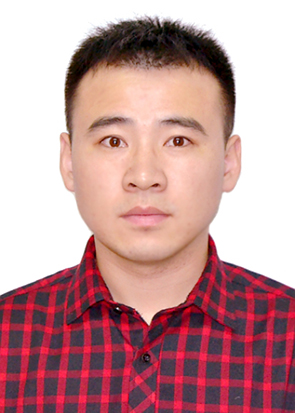}}]{Fei Ma} (Member, IEEE) received the B.S., M.S., and Ph.D. degrees in electronic and information engineering from Beihang University, Beijing, China, in 2013, 2016, and 2020, respectively. From 2017 to 2018, he was a Research Fellow with the Department of Electrical Engineering, McGill University, Montreal, Canada. He is currently an Associate Professor with the College of Information Science and Technology, Beijing University of Chemical Technology, Beijing. His research interests include synthetic aperture radar (SAR) image processing, machine learning, and artificial intelligence.
\end{IEEEbiography}
\vspace{-10 mm} 
\begin{IEEEbiography}[{\includegraphics[width=1in,height=1.25in,clip,keepaspectratio]{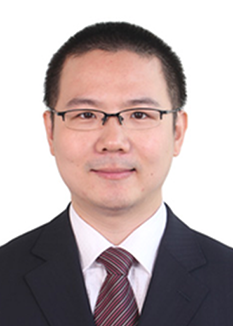}}]{Fan Zhang}
(Senior Member, IEEE) received the B.E. degree in communication engineering from the Civil Aviation University of China, Tianjin, China, in 2002, the M.S. degree in signal and information processing from Beihang University, Beijing, China, in 2005, and the Ph.D. degree in signal and information processing from the Institute of Electronics, Chinese Academy of Sciences, Beijing, in 2008. From 2013 to 2015, he was a Visiting Scholar working with Prof. Martin D. F. Wong with the Coordinated Science Laboratory, University of Illinois Urbana-Champaign, Urbana, IL, USA. He is currently a Full Professor of electronic and information engineering with the Beijing University of Chemical Technology, Beijing. He has authored or coauthored more than 100 peer-reviewed articles, including IEEE TGRS, ISPRS Journal RS, CVPR, and ICCV. His research interests include synthetic aperture radar system simulation, SAR image interpretation and artificial intelligence.
\end{IEEEbiography}

\end{document}